\documentclass[aps,11pt]{revtex4}

\usepackage{graphicx}
\usepackage{amsmath,amssymb}
\usepackage{subfigure}
\usepackage{float}
\usepackage{placeins}
\usepackage{array}
\usepackage{xcolor}
\definecolor{VelevenRed}{RGB}{202,0,0}
\DeclareRobustCommand{\Veleven}[1]{\textcolor{VelevenRed}{#1}}
\usepackage{hyperref}
\hypersetup{hypertexnames=false,
  pdftitle={Gravitational exceptional points and hyperbolicity of spontaneously scalarized black holes in Einstein--scalar--Gauss--Bonnet gravity},
  pdfauthor={De-Cheng Zou, Ming Zhang, Chao-Ming Zhang, Yun Soo Myung}}
\newcommand{\ii}{\mathrm{i}}
\graphicspath{{figures/}}

\newcommand{\axialprofile}[2][]{%
  \resizebox{.315\textwidth}{!}{%
    \setlength{\unitlength}{1bp}%
    \begin{picture}(164.16,122.56)
      \put(0,0){\includegraphics[trim=0 20bp 0 0,clip]{#2}}
      \put(146,106){\scriptsize\thesubfigure}
      #1%
    \end{picture}}}
\newcommand{\axialprofilelegend}[1]{%
  \put(96,91){\includegraphics[viewport=32 4 88 17,clip]{#1}}%
  \put(97,79){\includegraphics[viewport=91 4 149 17,clip]{#1}}}

\begin{document}
\setlength{\subfigtopskip}{2pt}
\setlength{\subfigcapskip}{2pt}
\setlength{\subfigbottomskip}{1pt}
\setlength{\textfloatsep}{14pt plus 3pt minus 4pt}
\setlength{\floatsep}{10pt plus 3pt minus 3pt}
\setlength{\intextsep}{12pt plus 2pt minus 3pt}
\renewcommand{\floatpagefraction}{0.72}
\setcounter{topnumber}{3}
\setcounter{bottomnumber}{2}
\setcounter{totalnumber}{4}
\renewcommand{\topfraction}{0.90}
\renewcommand{\bottomfraction}{0.70}
\renewcommand{\textfraction}{0.10}

\title{Gravitational exceptional points and hyperbolicity of spontaneously scalarized black holes in Einstein--scalar--Gauss--Bonnet gravity}

\author{De-Cheng Zou$^{1}$\footnote{\href{mailto:dczou@jxnu.edu.cn}{dczou@jxnu.edu.cn}},
Ming Zhang$^{2}$\footnote{\href{mailto:mingzhang0807@126.com}{mingzhang0807@126.com}},
Chao-Ming Zhang$^{3}$\footnote{\href{mailto:chaomingzhang70@gmail.com}{chaomingzhang70@gmail.com}},
and Yun Soo Myung$^{4}$\footnote{Corresponding author. \href{mailto:ysmyung@inje.ac.kr}{ysmyung@inje.ac.kr}}}

\affiliation{$^{1}$School of Physics, Jiangxi Normal University, Nanchang 330022, China\\
$^{2}$Faculty of Science, Xihang University, Xi'an 710077, China\\
$^{3}$Department of Physics, Nanchang University, Nanchang, 330031, China\\
$^{4}$Center for Quantum Spacetime, Sogang University, Seoul 04107, Republic of Korea}

\date{\today}

\begin{abstract}
We study gravitational quasinormal modes and hyperbolicity of spontaneously scalarized black holes belonging to the $n=0$ branch in Einstein--scalar--Gauss--Bonnet (EsGB) gravity with an exponential scalar coupling to the Gauss--Bonnet (GB) term.
In the two-dimensional parameter space of the scalar coupling parameter $b$ and the horizon scalar field $\phi_H$, we find that the hyperbolic domain lies entirely within the domain of existence of the $n=0$ branch.
The hyperbolicity boundary is determined by polar perturbations at small $b$ and axial perturbations at large $b$.
Within this hyperbolic domain, the fundamental mode and its first overtone coalesce at four second-order exceptional points (EPs) in the axial and metric-led (polar) sectors for $\ell=2,3$.
To study the properties of these EPs, we examine the effective potentials, track the two modes along closed loops in parameter space, and perform time-domain evolutions in both the axial and polar sectors.
We find that the two modes are exchanged upon encircling each EP.
Finally, the examined axial and polar gravitational modes, together with the fundamental radial ($\ell=0$) mode, are damped on the hyperbolic backgrounds considered.

\end{abstract}

\maketitle

\section{Introduction}\label{sec:intro}

The complex frequencies of black-hole quasinormal modes (QNMs) describe  the oscillation frequencies and damping rates for the ringdown phase~\cite{Kokkotas:1999bd,Berti:2009kk,Konoplya:2011qq}.
The purely ingoing boundary condition at the event horizon and purely outgoing boundary condition at spatial infinity render the QNM eigenvalue problem non-Hermitian.
It is quite interesting to note that as two parameters for describing black holes vary, two frequencies and their eigenfunctions can coalesce at an exceptional point (EP)~\cite{Heiss:2012qla}.
Near a second-order EP, the frequency separation scales as the square root of the distance to the EP in parameter space and encircling the EP along a closed loop exchanges the two modes.
The associated double pole of the Green's function produces a term proportional to $t\cdot  e^{-\ii\omega_{\rm EP}t}$ in the ringdown waveform, where $\omega_{\rm EP}$ denotes the coalescent frequency.

EPs have been found for massive scalar perturbations around Kerr black holes~\cite{Cavalcante:2024kerr} and scalar perturbations around hairy and Rastall black holes~\cite{Cheng:2026hairy,Zhang:2026rastallEP}.
In Kerr--Newman spacetimes, QNM spectra exhibit avoided crossings where two frequencies reach a nonzero minimum separation~\cite{Dias:2022oqm}, whereas  studies of coupled perturbations of Kerr--Newman, Einstein--Maxwell--axion, and dynamical Chern--Simons black holes have found mode coalescence~\cite{Arcos:2026kn,Destounis:2026kn,Zhao:2026nce,Takahashi:2026ema,Jenks:2026tae}.
For vacuum Schwarzschild black holes, localized deformations of the Regge--Wheeler potential~\cite{Regge:1957td} far from the photon sphere can substantially shift the fundamental frequency~\cite{Cheung:2021bol}, bring two QNMs to an EP~\cite{Cao:2025exceptionalline}, and break axial--polar isospectrality ~\cite{OuldElHadj:2026vym,OuldElHadj:2026esa}.
In the Nariai limit, where the black hole and cosmological horizons coincide, solving  wave equation leads to  a semianalytic analysis of nearly coalescent modes~\cite{Nakamoto:2026lyo}.
Resonant excitation near avoided crossings and time-domain comparisons between a double pole and two closely spaced simple poles have also been investigated in Refs.~\cite{Motohashi:2024fwt,Oshita:2025ibu,Macedo:2025ep,Zhang:2026ep,Destounis:2026xvd}.

In Einstein--scalar--Gauss--Bonnet (EsGB) gravity, a Schwarzschild black hole can acquire a  scalar hair through spontaneous scalarization~\cite{Damour:1993hw}. A coupling function $f(\phi)$ with $f_\phi(0)=0$ and $f_{\phi\phi}(0)>0$ endowed  scalar perturbation around the Schwarzschild geometry with a negative effective mass around the horizon. This  made  Schwarzschild solution unstable below the critical mass where the $n=0$ branch of scalarized black holes bifurcates from Schwarzschild one~\cite{Doneva:2017bvd,Silva:2017uqg,Antoniou:2017acq,Doneva:2022ewd}.
On this branch, the scalar field modifies both the background geometry and the propagation speeds for perturbations.
Radial perturbation analyses for $\ell=0$~\cite{Blazquez-Salcedo:2018jnn,Silva:2018qhn,Myung:2018iyq} have shown that the stability of this branch  depends on the form of the coupling function.
Well-posed dynamical evolutions of EsGB gravity~\cite{Kovacs:2020pns,East:2021bqk} together with analyses of perturbation propagation speeds~\cite{Ripley:2019aqj,Minamitsuji:2024twp} further have shown that the perturbation equations lose hyperbolicity beyond a boundary existing in the scalarized parameter space.
Earlier computations with the exponential coupling for $b=6$ determined the axial and polar QNMs around scalarized black holes and distinguished the metric-led (polar)  mode  from scalar-led (polar)  mode for the coupled perturbation system~\cite{Blazquez-Salcedo:2020rhf,Blazquez-Salcedo:2020caw},  reducing to the metric and scalar QNM spectra of Schwarzschild, respectively, in the zero-scalar limit.
Rotating spontaneously scalarized black holes~\cite{Cunha:2019dwb}, their QNMs~\cite{Xiong:2024urw}, and spin-induced nonlinearly scalarized Kerr black holes~\cite{Lai:2026vxs} have also been studied.

In this work, we investigate whether the fundamental gravitational QNM and its first overtone coalesce within the hyperbolic domain of scalarized black holes belonging to the $n=0$ branch when choosing an exponential coupling. Because the $n=0$ branch of scalarized solutions forms a one-parameter family at fixed scalar coupling $b$, we vary $b$ together with the rescaled horizon scalar $y_H=\sqrt{b}\,\phi_H$ and track the axial and metric-led (polar) modes with $\ell=2$ and $3$. The QNM spectra are computed via Chebyshev pseudospectral collocation~\cite{Jansen:2017oag,Lin:2016sch,Jaramillo:2020tuu} and cross-checked by direct integration~\cite{Chandrasekhar:1975zza}. For each EP, we examine hyperbolicity, radial stability, closed-loop mode exchange, and Puiseux scaling. In the polar sector, we reduce  its coupled equations to two-field master equations and vary the off-diagonal metric--scalar coupling at fixed background to clarify its role in mode coalescence. Furthermore, we evolve the axial and coupled polar  equations in the time domain at the EPs and at avoided crossings on nearby fixed-$b$ branches.

The paper is organized as follows. In Sec.~\ref{sec:model}, we construct the scalarized black hole solutions numerically, belonging to the $n=0$ branch. Sec.~\ref{sec:methods} is devoted to describing the perturbation equations,  two polar master equations, the criteria for hyperbolicity and radial stability, and the QNM methods. In Sec.~\ref{sec:results}, we analyze the gravitational EPs, the polar effective potentials and metric--scalar coupling, and the axial and polar ringdown waveforms. Finally, conclusions and discussion are presented in Sec.~\ref{sec:conclusion}.

\section{Scalarized black hole solutions}\label{sec:model}\label{sec:bg}

In units $G=c=1$, the action of EsGB gravity is defined as ~\cite{Doneva:2017bvd,Silva:2017uqg}
\begin{equation}\label{eq:action}
 S=\frac{1}{16\pi}\int d^4x\sqrt{-g}\,
 \left[R-2\nabla_a\phi\nabla^a\phi+\lambda^2 f(\phi)\mathcal{G}\right],
\end{equation}
where $\lambda$ is the Gauss--Bonnet (GB) coupling constant with dimensions of length and $\mathcal{G}=R_{abcd}R^{abcd}-4R_{ab}R^{ab}+R^2$ represents the GB invariant.
The exponential coupling function is taken as~\cite{Doneva:2017bvd}
\begin{equation}\label{eq:fb}
 f(\phi)=f_b(\phi)=\frac{1-e^{-b\phi^2}}{2b},
\end{equation}
where the dimensionless scalar coupling  parameter $b>0$ sets a characteristic field scale $b^{-1/2}$.
Differentiation with respect to the scalar denoted by a subscript $\phi$  gives
\begin{equation}\label{eq:fb_derivative}
 f_\phi=\phi e^{-b\phi^2}.
\end{equation}
Variations of the action in Eq.~\eqref{eq:action} with respect to $g^{ab}$ and $\phi$ lead to Einstein and scalar equations as~\cite{Blazquez-Salcedo:2018jnn}
\begin{align}
 G_{ab}+4\lambda^2 P_{acbd}\nabla^c\nabla^d f
 &=2\nabla_a\phi\nabla_b\phi-g_{ab}(\nabla\phi)^2,\label{eq:eom}\\
 \Box\phi &=-\frac{\lambda^2}{4}f_\phi\mathcal{G},\label{eq:KG}
\end{align}
where the double dual of the Riemann tensor is given by
\begin{equation}\label{eq:ptensor}
 P_{abcd}=R_{abcd}+g_{ad}R_{bc}-g_{ac}R_{bd}
 +g_{bc}R_{ad}-g_{bd}R_{ac}
 +\frac{R}{2}(g_{ac}g_{bd}-g_{ad}g_{bc}).
\end{equation}

Since $f_\phi(0)=0$, the Schwarzschild metric with $\phi=0$ solves Eqs.~\eqref{eq:eom} and \eqref{eq:KG}.
Linearizing Eq.~\eqref{eq:KG} about this background yields~\cite{Doneva:2017bvd,Silva:2017uqg}
\begin{equation}\label{eq:zero}
 \left(\Box+\frac{12\lambda^2 M^2}{r^6}\right)\delta\phi=0,
\end{equation}
when using $\mathcal{G}=48M^2/r^6$ and $f_{\phi\phi}(0)=1$.
Here, we note that the effective mass squared of $\mu_{\rm eff}^2=-12\lambda^2M^2/r^6$ is independent of $b$.
The nodeless static  scalar zero mode  being regular at the horizon and vanishing at infinity, appears  at threshold of $M_{\rm bif}/\lambda\simeq0.587$, where the fundamental ($n=0$) branch bifurcates from the bald Schwarzschild solution. Although higher-node ($n\ge1$) branches also appear from solving the static scalar equation, we focus on the $n=0$ branch here. 

To construct the $n=0$ branch of scalarized black holes, we use the static, spherically symmetric metric
\begin{equation}\label{eq:metric}
 ds^2=-A(r)\,dt^2+\frac{dr^2}{B(r)}
     +r^2(d\theta^2+\sin^2\theta\,d\varphi^2)
\end{equation}
with  a radial scalar $\phi=\phi(r)$. Two $\{tt\}$ and $\{rr\}$ components of Eq.~\eqref{eq:eom} give~\cite{Doneva:2017bvd,Blazquez-Salcedo:2018jnn}
\begin{align}
 0&=1-B-rB'-Br^2\phi'^2+2\lambda^2(3B-1)B'f'
     +4\lambda^2 B(B-1)f'',\label{eq:staticradial}\\
 0&=1-B+Br^2\phi'^2-\frac{BA'}{A}
     \left[r+2\lambda^2(1-3B)f'\right],\label{eq:staticrr}
\end{align}
while the scalar equation takes the form
\begin{equation}
 0=B\phi''+\left(\frac{B'}{2}+\frac{BA'}{2A}+\frac{2B}{r}\right)\phi'
     +\frac{\lambda^2}{4}f_\phi\mathcal{G}.\label{eq:staticphi}
\end{equation}
Primes denote derivatives with respect to $r$, but  with $f'=f_\phi\phi'$ and $f''=f_{\phi\phi}\phi'^2+f_\phi\phi''$.
Considering  Eq.~\eqref{eq:metric}, the GB invariant reads off as 
\begin{equation}\label{eq:backgroundGB}
 \mathcal{G}=\frac{2}{r^2}\left[B(B-1)\left(\frac{2A''}{A}-\frac{A'^2}{A^2}\right)
 +(3B-1)\frac{A'B'}{A}\right].
\end{equation}

At the nonextremal event horizon $r=r_H$, the metric functions satisfy $A(r_H)=B(r_H)=0$, and their radial derivatives $A'(r_H)$ and $B'(r_H)$ are finite and nonzero.  The scalar field takes the horizon scalar $\phi_H=\phi(r_H)$ at the horizon.
Expanding Eqs.~\eqref{eq:staticradial}--\eqref{eq:staticphi} near the horizon gives a quadratic equation for $\phi'(r_H)$. Horizon regularity due to GB coupling requires its normalized discriminant to be positive as ~\cite{Doneva:2017bvd,Blazquez-Salcedo:2018jnn} 
\begin{equation}\label{eq:horizonreg}
 \Delta_H=1-\frac{24\lambda^4 f_\phi(\phi_H)^2}{r_H^4}>0.
\end{equation}
The root for recovering the Schwarzschild limit determines the radial derivatives existing in the near-horizon expansion 
\begin{equation}\label{eq:slopes}
 \phi'(r_H)=-\frac{6\lambda^2 f_\phi(\phi_H)}{r_H^3(1+\sqrt{\Delta_H})},\qquad
 B'(r_H)=\frac{1}{r_H+2\lambda^2 f_\phi(\phi_H)\phi'(r_H)}.
\end{equation}

On the other hand, asymptotic flatness with a vanishing scalar at infinity imposes~\cite{Doneva:2017bvd,Blazquez-Salcedo:2018jnn}
\begin{equation}\label{eq:bgbc}
 A=1-\frac{2M}{r}+O(r^{-2}),\qquad
 B=1-\frac{2M}{r}+O(r^{-2}),\qquad
 \phi=\frac{Q_s}{r}+O(r^{-2}),
\end{equation}
where $M$ and $Q_s$ are the ADM mass and scalar charge, respectively, while the normalization $A(\infty)=1$ fixes the overall normalization of $A$ and hence,  $A'(r_H)$. This scalar hair is secondary because the scalar charge $Q_s$ depends on the other parameters. 
Eqs.~\eqref{eq:eom} and~\eqref{eq:KG} are invariant under $(r,t,\lambda)\to\alpha(r,t,\lambda)$ at fixed $\phi$ and $b$, so that  $\lambda$ sets the length scale and we take $\lambda=1$ below.
The symmetry of $\phi\to-\phi$ allows us to take $\phi_H>0$.
In terms of the rescaled scalar $y=\sqrt{b}\,\phi$, the coupling derivative $f_\phi(\phi)=b^{-1/2}y e^{-y^2}$ peaks at $y=1/\sqrt{2}$ and  with $y_H=\sqrt{b}\,\phi_H$, the maximum of $f_\phi$ is located  beyond the horizon for $y_H>1/\sqrt{2}$.
Eq.~\eqref{eq:slopes} determines $\phi'(r_H)$ and $B'(r_H)$. At fixed $(b,y_H)$, we may  determine $r_H/\lambda$ by shooting for a nodeless scalar solution with $\phi(\infty)=0$. 

It is interesting to note that at fixed $b$, the resulting static solutions form  one parameter family, so that the scalar charge is fixed by the mass $M$, leading to a secondary charge. Varying $(b,y_H)$ spans the two-dimensional parameter space of $n=0$ branch.
We can  extract $M$ and $Q_s$ from the asymptotic expansion of the metric functions and scalar through $\mathcal{O}(r^{-4})$-order.

\begin{figure}[H]
\centering
\subfigure[\enspace$Q_s/\lambda$ vs.\ $\phi_H$]{\includegraphics[width=.485\textwidth]{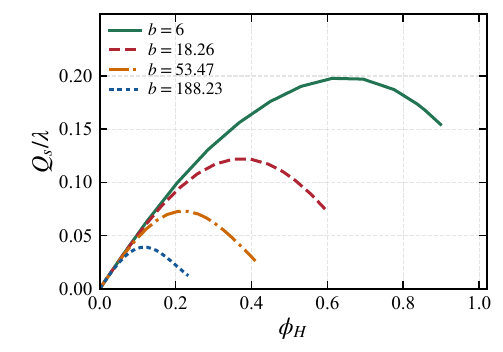}\label{fig:static:field}}%
\hfill
\subfigure[\enspace$Q_s/\lambda$ vs.\ $M/\lambda$]{\includegraphics[width=.485\textwidth]{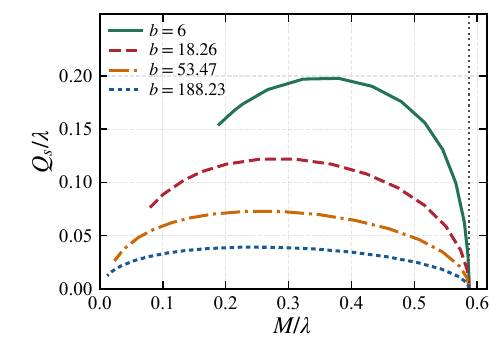}\label{fig:static:charge}}%
\caption{Scalar charges as functions of $\phi_H$ and $M/\lambda$ on the nodeless $n=0$ branch for four $b$. The dotted line in (b) represents the common bifurcation mass at $M/\lambda=M_{\rm bif}/\lambda=0.587$.}\label{fig:static}
\end{figure}

On the $n=0$ branch, we observe from Fig.~\ref{fig:static} that the scalar charge  $Q_s$ increases and it decreases as $\phi_H$ increases, while  the scalar charge $Q_s$ first increases and then decreases to zero  as $M$ increases toward $M_{\rm bif}$.
Here, the maximum value of $Q_s/\lambda$ decreases from $0.198$ at $b=6$ to $0.039$ at $b=188.23$.
Because $f_\phi(\phi_H)$ decays exponentially for $y_H>1/\sqrt{2}$, $\Delta_H$ attains a positive minimum near $y_H\simeq 1.1\text{--}1.3$ and then, it  rises with $y_H$ along all four cases in Fig.~\ref{fig:static}.
The hyperbolicity of these solutions will be  examined in Sec.~\ref{sec:hyperbolicity}.

\section{Perturbations, hyperbolicity, and quasinormal modes}\label{sec:methods}
\subsection{Axial perturbations}\label{sec:axial}
 Perturbation fields  are decomposed into spherical harmonics with time dependence $e^{-\ii\omega t}$.
Spherical symmetry allows setting $m=0$, and we denote $L=\ell(\ell+1)$.
For $\ell\ge2$, the axial metric perturbations are  decoupled from the scalar field.
In the Regge--Wheeler gauge~\cite{Regge:1957td}, the axial perturbation takes the matrix form
\begin{equation}\label{eq:axialfields}
 h_{ab}=e^{-\ii\omega t}
 \begin{pmatrix}
 0 & 0 & 0 & h_0 \\
 0 & 0 & 0 & h_1 \\
 0 & 0 & 0 & 0 \\
 h_0 & h_1 & 0 & 0
 \end{pmatrix}\sin\theta\,\partial_\theta Y_{\ell 0},
\end{equation}
where $h_0$ and $h_1$ depend only on $r$.

The radial derivatives of $f$ enter the coefficients that govern axial wave propagation~\cite{Blazquez-Salcedo:2020rhf,Blazquez-Salcedo:2020caw}
\begin{equation}\label{eq:axialcoef}
 \mathcal{F}=1-2\lambda^2B'f'-4\lambda^2 Bf'',\qquad
 \mathcal{G}_{\rm ax}=1-\frac{2\lambda^2 BA'}{A}f',\qquad
 \mathcal{H}=1-\frac{4\lambda^2 B}{r}f'.
\end{equation}
All three coefficients reduce to unity in the  limit of $\lambda^2\to0$.
Eliminating $h_0$ from the linearized metric equations and defining $W=\sqrt{AB}\,\mathcal{G}_{\rm ax}h_1$ leads to
\begin{equation}\label{eq:Weq}
 W''+\left(\frac{A'}{2A}+\frac{B'}{2B}-\frac{\mathcal{F}'}{\mathcal{F}}-\frac{2}{r}\right)W'
 +\frac{\mathcal{F}}{AB\mathcal{G}_{\rm ax}}
 \left[\omega^2-\frac{A(L-2)\mathcal{G}_{\rm ax}}{r^2\mathcal{H}}\right]W=0.
\end{equation}

Restoring the time dependence and defining $\Psi_{\rm ax}=e^{-\ii\omega t}W/[r(\mathcal{F}\mathcal{G}_{\rm ax})^{1/4}]$ casts Eq.~\eqref{eq:Weq} into the Schr\"odinger-type equation
\begin{equation}\label{eq:axwave}
 \left[-\partial_t^2+\partial_{\rho_{\rm ax}}^2-V_{\rm ax}(r)\right]\Psi_{\rm ax}=0,
\end{equation}
where the axial tortoise coordinate $\rho_{\rm ax}$ is defined up to an additive constant by
\begin{equation}\label{eq:axtortoise}
 \frac{d\rho_{\rm ax}}{dr}=\sqrt{\frac{\mathcal{F}}{AB\mathcal{G}_{\rm ax}}}.
\end{equation}
The corresponding effective potential in Eq.~\eqref{eq:axwave} is given by
\begin{align}
 V_{\rm ax}={}&\frac{A(L-2)\mathcal{G}_{\rm ax}}{r^2\mathcal{H}}
 +\frac{AB\mathcal{G}_{\rm ax}}{r\mathcal{F}}
 \left(\frac{2}{r}-\frac{A'}{2A}-\frac{B'}{2B}+\frac{\mathcal{F}'}{\mathcal{F}}\right)\nonumber\\
 &-\frac14\frac{d^2\ln(\mathcal{F}\mathcal{G}_{\rm ax})}{d\rho_{\rm ax}^2}
 +\frac1{16}\left[\frac{d\ln(\mathcal{F}\mathcal{G}_{\rm ax})}{d\rho_{\rm ax}}\right]^2.
 \label{eq:axpot}
\end{align}
In the Schwarzschild limit, $A=B=1-2M/r$ and $\phi=0$, this expression reduces to the Regge--Wheeler potential
\begin{equation}\label{eq:RW}
 V_{\rm RW}(r)=\left(1-\frac{2M}{r}\right)
 \left[\frac{L}{r^2}-\frac{6M}{r^3}\right].
\end{equation}

\subsection{Polar perturbations and two-field master equations}\label{sec:polar}

The polar metric perturbations are coupled to the scalar perturbation.
In the Regge--Wheeler gauge, the polar  perturbations for $\ell\ge2$ read off as 
\begin{equation}\label{eq:polarfields}
 h_{ab}=e^{-\ii\omega t}Y_{\ell 0}
 \begin{pmatrix}
 A H_0 & H_1 & 0 & 0 \\
 H_1 & H_2/B & 0 & 0 \\
 0 & 0 & r^2 K & 0 \\
 0 & 0 & 0 & r^2 K\sin^2\theta
 \end{pmatrix}.
\end{equation}
The four perturbation functions $H_0$, $H_1$, $H_2$, and $K$ depend only on $r$.
The scalar perturbation is expanded as 
\begin{equation} \label{scalar-p}
\delta\phi=e^{-\ii\omega t}\chi(r)Y_{\ell 0}
\end{equation}
and we write the radial perturbation of the coupling function as $\delta f=f_\phi\chi$.

The $tr$, $rr$, $ti$ and $ri$ components (with angular index $i\in\{\theta,\varphi\}$) of the linearized metric equations give, respectively,
\begin{align}
0&=\frac{L\mathcal{H}}{2r^2}H_1-\frac{\ii\omega}{r^2}\Big[r+2\lambda^2(1-3B)f'\Big]H_2-\frac{\ii\omega\mathcal{H}}{2}\Big(\frac{A'}{A}-\frac{2}{r}\Big)K+\ii\omega\mathcal{H}\,K'\nonumber\\
&\quad+\frac{2\ii\omega\lambda^2(B-1)}{r^2}\Big[\frac{A'}{A}\delta f-2(\delta f)'\Big]+2\ii\omega\phi'\chi,\label{eq:polartr}\displaybreak[1]\\[3pt]
0&=\Big[r+2\lambda^2(1-3B)f'\Big]\Big(H_0'+\frac{2\ii\omega}{A}H_1\Big)+\Big(\frac{1}{B}-\frac{6\lambda^2 BA'}{A}f'\Big)H_2-\frac{L\mathcal{H}}{2B}H_0\nonumber\\
&\quad-r\Big[1+\frac{A'}{2A}(r-12\lambda^2 Bf')\Big]K'+\Big[\frac{(L-2)\mathcal{G}_{\rm ax}}{2B}-\frac{\omega^2 r^2\mathcal{H}}{AB}\Big]K\nonumber\\
&\quad+2\lambda^2(3B-1)\frac{A'}{A}(\delta f)'+\lambda^2\Big[\frac{4(B-1)\omega^2}{AB}-\frac{2LA'}{Ar}\Big]\delta f+2r^2\phi'\chi',\label{eq:polarrr}\displaybreak[1]\\[3pt]
0&=B\mathcal{H}\,H_1'+\Big[B\mathcal{H}'+\frac{\mathcal{H}}{2}\Big(B'+\frac{BA'}{A}\Big)\Big]H_1+\ii\omega\mathcal{H}\,H_2+\ii\omega\mathcal{F}\,K-\frac{4\ii\omega\lambda^2 B'}{r}\delta f,\label{eq:polartA}\displaybreak[1]\\[3pt]
0&=\frac{\mathcal{H}}{2}H_0'+\frac{\mathcal{H}}{4}\Big(\frac{A'}{A}-\frac{2}{r}\Big)H_0+\frac{\ii\omega\mathcal{H}}{2A}H_1+\frac{2+(r-12\lambda^2 Bf')A'/A}{4r}H_2-\frac{\mathcal{G}_{\rm ax}}{2}K'\nonumber\\
&\quad+\frac{2\lambda^2 BA'}{Ar}(\delta f)'-\frac{2\lambda^2 BA'}{Ar^2}\delta f-2\phi'\chi.\label{eq:polarrA}
\end{align}
The trace-free angular equation imposes one algebraic constraint
\begin{equation}
0=\mathcal{F}\,H_0-\mathcal{G}_{\rm ax}H_2+2\lambda^2\Big(\frac{A'B'}{A}+\frac{2BA''}{A}-\frac{BA'^2}{A^2}\Big)\delta f.\label{eq:polarconstraint}
\end{equation}
Linearizing Eq.~\eqref{eq:KG} gives the equation for $\chi$
\begin{align}
0&=B\chi''+\Big(\frac{B'}{2}+\frac{BA'}{2A}+\frac{2B}{r}\Big)\chi'+\Big(\frac{\omega^2}{A}-\frac{L}{r^2}+\frac{\lambda^2}{4}f_{\phi\phi}\mathcal{G}\Big)\chi+\frac{B\phi'}{2}(-H_0'-H_2'+2K')\nonumber\\
&\quad-\Big[B\phi''+\Big(\frac{B'}{2}+\frac{BA'}{2A}+\frac{2B}{r}\Big)\phi'\Big]H_2-\frac{\ii\omega B\phi'}{A}H_1+\frac{\lambda^2}{4}f_\phi\delta\mathcal{G}_\ell,\label{eq:compactscalar}
\end{align}
where the harmonic component of the linearized GB invariant is
\begin{align}
\delta\mathcal{G}_\ell&=-\frac{4B(B-1)}{r^2}H_0''-\frac{2}{r^2}\Big[(3B-1)B'+2B(B-1)\frac{A'}{A}\Big]H_0'+\frac{2LB'}{r^3}H_0\nonumber\\
&\quad-\frac{8\ii\omega B(B-1)}{Ar^2}H_1'-\frac{4\ii\omega(3B-1)B'}{Ar^2}H_1-\frac{2B(3B-1)A'}{Ar^2}H_2'\nonumber\\
&\quad-\frac{2}{r^2}\Big[(6B-1)\frac{A'B'}{A}+2B(2B-1)\frac{A''}{A}-B(2B-1)\frac{A'^2}{A^2}-\frac{2(B-1)\omega^2}{A}+\frac{LBA'}{Ar}\Big]H_2\nonumber\\
&\quad+\frac{4B^2A'}{Ar}K''+\frac{2B}{r^2}\Big[\frac{4BA'}{A}+r\Big(\frac{3A'B'}{A}+\frac{2BA''}{A}-\frac{BA'^2}{A^2}\Big)\Big]K'\nonumber\\
&\quad+\Big[\frac{2-L}{r^2}\Big(\frac{A'B'}{A}+\frac{2BA''}{A}-\frac{BA'^2}{A^2}\Big)+\frac{4\omega^2 B'}{Ar}\Big]K.\label{eq:deltaGB}
\end{align}
For the Schwarzschild solution with $\phi'=f_\phi=0$, the scalar and metric equations are  decoupled.
The scalar equation then reduces to the spherical harmonic decomposition of Eq.~\eqref{eq:zero}.

We follow the even-parity reduction of scalar--tensor perturbations~\cite{Kobayashi:2014wsa}, to study the polar effective potentials and the time evolution.  It would be better to  replace $-\ii\omega$ by $\partial_t$ in Eqs.~\eqref{eq:polartr}--\eqref{eq:deltaGB} and introduce $X(t,r)$ through $H_1=\partial_t X$.
The $tr$ and $ti$ equations then become total time derivatives. For the propagating modes, we integrate once in time  and  set the time-independent integration functions to zero.
Equations~\eqref{eq:polartA} and~\eqref{eq:polarconstraint} are expressed as
\begin{align}
 H_2 &= B X' + \Big[\frac{B\mathcal{H}'}{\mathcal{H}}+\frac{1}{2}\Big(B'+\frac{BA'}{A}\Big)\Big]X - \frac{\mathcal{F}}{\mathcal{H}}K + \frac{4\lambda^2 B' f_\phi}{r\mathcal{H}}\chi, \label{eq:pol_H2_elim}\\
 H_0 &= \frac{\mathcal{G}_{\rm ax}}{\mathcal{F}}H_2 - \frac{2\lambda^2\alpha_{\rm GB} f_\phi}{\mathcal{F}}\chi, \label{eq:pol_H0_elim}
\end{align}
where $\alpha_{\rm GB}=A'B'/A+2BA''/A-BA'^2/A^2$ and $\mathcal C=r+2\lambda^2(1-3B)f'$.
We substitute  Eq.~\eqref{eq:pol_H2_elim} into the integrated $tr$ equation and collect the radial derivatives with the generalized Zerilli--Moncrief variables~\cite{Zerilli:1970se,Moncrief:1974am}
\begin{equation}\label{eq:pol_Psi_def}
 \Psi=K+uX+v\chi,\qquad
 u=-\frac{B\mathcal C}{r^2\mathcal H},\qquad
 v=-\frac{4\lambda^2(B-1)f_\phi}{r^2\mathcal H}. 
\end{equation}
Then,  the integrated $tr$ constraint reduces to an algebraic relation
\begin{equation}\label{eq:pol_X_alg}
 \mathcal Z(r) X = \Psi' - d_\Psi(r)\Psi - d_\chi(r)\chi,
\end{equation}
where three background-dependent quantities are given by 
\begin{equation}\label{eq:polar_constraint_coefficients}
\begin{aligned}
 \mathcal Z&=u'+\frac{L}{2r^2}
 -u\left(\frac{\mathcal H'}{\mathcal H}+\frac{B'}{2B}+\frac{A'}{2A}+d_\Psi\right),\\
 d_\Psi&=\frac{A'}{2A}-\frac1r-\frac{\mathcal C\mathcal F}{r^2\mathcal H^2},\\
 d_\chi&=v'-v d_\Psi-\frac{2\phi'}{\mathcal H}
 +\frac{4\lambda^2\mathcal C B'f_\phi}{r^3\mathcal H^2}
 -\frac{2\lambda^2(B-1)}{r^2\mathcal H}
 \left(\frac{A'}{A}f_\phi-2f_{\phi\phi}\phi'\right).
\end{aligned}
\end{equation}
In the Schwarzschild limit, one recovers $\mathcal Z=(\nu r+3M)/r^3$ with $\nu=(\ell-1)(\ell+2)/2$. Outside the horizon, $\mathcal Z$ remains positive on all scalarized backgrounds, so Eq.~\eqref{eq:pol_X_alg} determines $X$ uniquely.

Let $E_{rr}$ and $E_{ri}$ denote the right-hand sides of Eqs.~\eqref{eq:polarrr} and~\eqref{eq:polarrA} in the time domain. In the $E_{rr}-2\mathcal C E_{ri}/\mathcal H$ combination, the $H_0'$ terms cancel and the time derivatives are combined into $r^2\mathcal H\,\partial_t^2\Psi/(AB)$.
In Eq.~\eqref{eq:compactscalar}, we  may eliminate $H_0'$ and $H_0''$ when  using Eq.~\eqref{eq:polarrA} and its radial derivative. To remove the third radial derivative on $\Psi$, we introduce
\begin{equation}\label{eq:pol_tchi_def}
 \tilde\chi = \chi + \alpha(r)\Psi',\qquad
 \alpha(r) = -\frac{B\phi'\mathcal{H}}{\frac{(L+1-3B)\mathcal{H}}{r^2} + B\phi'^2}.
\end{equation}
Outside the horizon, $0<B<1$ implies that $L+1-3B>L-2\ge4$ for $\ell\ge2$. Together with $\mathcal H>0$, this ensures a positive denominator of $\alpha(r)$.

With $\chi=\tilde\chi-\alpha\Psi'$, we use the metric equation to eliminate $\partial_t^2\Psi$ and $\partial_r\partial_t^2\Psi$ from the scalar equation. Solving for $\partial_t^2\tilde\chi$ gives
\begin{equation}\label{eq:polar_principal}
 \partial_t^2\begin{pmatrix}\Psi\\ \tilde\chi\end{pmatrix}
 =
 \begin{pmatrix}ABc_{g,r}^2&0\\ c_{sg}&ABc_{s,r}^2\end{pmatrix}
 \partial_r^2\begin{pmatrix}\Psi\\ \tilde\chi\end{pmatrix}
 +\text{lower-order terms}.
\end{equation}
Here, the squared radial  speeds in the tortoise coordinate $dr_*/dr=(AB)^{-1/2}$ [with $r_*(3M)=0$] are given by 
\begin{equation}\label{eq:pol_cg2_cs2}
 c_{g,r}^2(r) = \frac{\mathcal{G}_{\rm ax}(r)}{\mathcal{F}(r)},\qquad
 c_{s,r}^2(r) = \frac{c_{0,r}^2(r)}{A(r)B(r)},
\end{equation}
where $c_{0,r}^2(r)$ is the squared radial speed of the $\ell=0$ (monopole) mode~\cite{Blazquez-Salcedo:2018jnn,Minamitsuji:2024twp}. We stress that  both speeds in Eq.~\eqref{eq:pol_cg2_cs2} approach unity at the horizon and at infinity and  their positivity ensures radial hyperbolicity, while the angular conditions will be  discussed in Sec.~\ref{sec:hyperbolicity}.

To remove the term $c_{sg}\Psi''$ from the scalar equation, we set
\begin{equation}\label{eq:pol_hchi_def}
 \hat\chi = \tilde\chi + \beta(r)\Psi,\qquad
 \beta(r) = \frac{c_{sg}(r)}{AB(c_{s,r}^2-c_{g,r}^2)},
\end{equation}
where the ratio is evaluated by continuity at the exterior radius $r_{\rm cross}$ at which the two squared radial speeds coincide.
In the transformed scalar equation, the coefficient of $\Psi''$ is $c_{sg}+AB(c_{g,r}^2-c_{s,r}^2)\beta$ and both $c_{sg}/(AB)$ and $c_{s,r}^2-c_{g,r}^2$ vanish simultaneously at $r_{\rm cross}$.
To evaluate $\beta$ smoothly across $r_{\rm cross}$, we subtract its leading analytic piece $\beta_0=\alpha\mathcal C\mathcal{F}/(r^2\mathcal{H}^2)$, interpolate the remainder across $|c_{s,r}^2-c_{g,r}^2|<10^{-4}$ with a cubic spline, and match it to its $O(r-r_H)$ near-horizon and $O(r^{-3})$ asymptotic behavior. On the polar EP backgrounds, this leaves the residual $\Psi''$ coefficient (divided by $AB$) at the $10^{-7}$ level.

Writing $(q_g,q_s)=(\Psi,\hat\chi)$ and substituting $\tilde\chi=\hat\chi-\beta\Psi$, we collect the radial derivatives in the form
\begin{equation}\label{eq:pol_reduced_sys}
 \partial_t^2 q_i = ABc_{i,r}^2 q_i'' + \sum_{j=g,s}\bigl(\mathcal{B}_{ij}q_j' + \mathcal{M}_{ij}q_j\bigr),
 \qquad i\in\{g,s\}.
\end{equation}
In numerical evaluation at any exterior radius $r_0$, acting with the spatial differential operator on the local test functions $q_j=1$, $r-r_0$, and $(r-r_0)^2/2$ (with the other fields setting to be zero) directly extracts $\mathcal{M}_{ij}(r_0)$, $\mathcal{B}_{ij}(r_0)$, and $ABc_{i,r}^2\delta_{ij}$, respectively.  Applying the quadratic test function prior to the redefinition~\eqref{eq:pol_hchi_def} likewise yields the principal-part matrix in Eq.~\eqref{eq:polar_principal}.
Setting $\Psi=W_g G$ and $\hat\chi=W_s S$, the diagonal first derivatives vanish when
\begin{equation}\label{eq:pol_mu_def}
 \mu_i(r)\equiv\frac{W_i'(r)}{W_i(r)}=\frac{1}{2}\left[\frac{(AB)'}{2AB}-\frac{\mathcal{B}_{ii}(r)}{ABc_{i,r}^2(r)}\right],\qquad i\in\{g,s\}.
\end{equation}
Fixing the integration constants by the large-$r$ normalization as $rW_g\to\nu+3M/r$ and $rW_s\to1$ (imposed at the outer boundary of the radial domain) brings the system to the canonical form
\begin{align}
 \partial_t^2 G - c_{g,r}^2\partial_{r_*}^2 G + P_{gS}\partial_{r_*} S + V_{gg} G + V_{gS} S &= 0, \label{eq:pol_master_G}\\
 \partial_t^2 S - c_{s,r}^2\partial_{r_*}^2 S + P_{Sg}\partial_{r_*} G + V_{Sg} G + V_{SS} S &= 0 \label{eq:pol_master_S}
\end{align}
with diagonal potentials and off-diagonal couplings
\begin{equation}\label{eq:pol_master_coeffs}
\begin{aligned}
 V_{ii}&=-ABc_{i,r}^2(\mu_i'+\mu_i^2)-\mathcal{B}_{ii}\mu_i-\mathcal{M}_{ii},\\
 P_{ij}&=-\frac{W_j}{W_i\sqrt{AB}}\,\mathcal{B}_{ij},\qquad
 V_{ij}=-\frac{W_j}{W_i}\left(\mathcal{M}_{ij}+\mathcal{B}_{ij}\mu_j\right),\qquad i\ne j .
\end{aligned}
\end{equation}
Hereafter, the scalar index $s$ is capitalized as $S$ in $P$, $V$, and $\widetilde V$.
Under a constant relative rescaling of $G$ and $S$, two products of $P_{gS}P_{Sg}$ and $V_{gS}V_{Sg}$ remain invariant. We use these products to compare the couplings on different backgrounds.

To compare  with $V_{\rm ax}$, we write each diagonal operator in its characteristic coordinate $d\rho_i/dr_*=1/c_{i,r}$ ($i\in\{g,s\}$)  with $\rho_g=\rho_{\rm ax}$.
For $U_i=G,S$ ($i=g,s$), the substitution of $U_i=\sqrt{c_{i,r}}\,\widetilde U_i$ removes the first derivative in $\rho_i$ and yields the Schr\"odinger-type potentials
\begin{equation}\label{eq:pol_V_schrod}
 \widetilde{V}_{ii}(r)=V_{ii}(r)-\frac{1}{2}\frac{d^2\ln c_{i,r}}{d\rho_i^2}+\frac{1}{4}\left(\frac{d\ln c_{i,r}}{d\rho_i}\right)^2,\qquad i\in\{g,s\}.
\end{equation}
In the Schwarzschild limit, we have  $c_{g,r}^2=c_{s,r}^2=1$ and all four off-diagonal coefficients vanish. The metric potential $\widetilde V_{gg}=V_{gg}$ reduces to the well-known Zerilli potential~\cite{Zerilli:1970se}
\begin{equation}\label{eq:pol_V_Zerilli}
 V_{\rm Z}(r)=\left(1-\frac{2M}{r}\right)\frac{2\nu^2(\nu+1)r^3+6\nu^2 M r^2+18\nu M^2 r+18M^3}{r^3(\nu r+3M)^2},
\end{equation}
whereas  $\widetilde{V}_{SS}(r)$ corresponds to the linearized scalar potential of  $(1-2M/r)(L/r^2+2M/r^3-12\lambda^2M^2/r^6)$.

To  evaluate the master equations and potential profilesnumerically, we integrate the background with an eighth-order Dormand--Prince solver and tabulate the coefficients on the logarithmic grid $\xi=\ln[(r-r_H)/r_H]\in[-11,9]$ ($\Delta\xi=0.004$), matched smoothly to the near-horizon expansion. In the Schwarzschild limit of $\widetilde{V}_{gg}\to V_{\rm Z}$,  Chebyshev collocation ($N=48$) recovers the $\ell=2,3$ gravitational fundamental modes to within $10^{-7}$.  On the scalarized backgrounds, the reduced master-equation coefficients match the direct linearization of six covariant perturbation equations to near machine precision  with residual $\Psi'''$ and diagonal first-derivative terms below $10^{-12}$. At both polar EPs, solving the two-field master equations~\eqref{eq:pol_master_G} and~\eqref{eq:pol_master_S} by Chebyshev collocation ($N=48$) reproduces the five-variable PS mean frequencies to within a few parts in $10^5$.

\subsection{Hyperbolicity and radial stability}\label{sec:hyperbolicity}

In the areal radius $r$, Eq.~\eqref{eq:axtortoise} yields the squared axial radial speed $AB\mathcal{G}_{\rm ax}/\mathcal{F}$, corresponding to $c_{\rm ax,r}^2=\mathcal{G}_{\rm ax}/\mathcal{F}$ in a local orthonormal frame.
The term proportional to $L$ in Eq.~\eqref{eq:axpot} gives the squared axial angular speed $c_{\rm ax,\Omega}^2=\mathcal{G}_{\rm ax}/\mathcal{H}$ in a local orthonormal frame.
In the polar sector, however,  retaining the leading terms at large $\ell$ with $\omega^2r^2/[A\ell(\ell+1)]$ fixed yields a dispersion relation whose two roots are the squared angular  speeds of the coupled metric and scalar perturbations.
We denote the smaller root by $c_{\rm pol,\Omega}^2$ and the larger root by $c_{\rm pol,\Omega+}^2$, while $c_{0,r}^2/(AB)$ denotes the squared radial speed of the monopole ($\ell=0$) mode in a local orthonormal frame.
Then, we impose the hyperbolicity conditions throughout the exterior of the horizon as~\cite{Minamitsuji:2024twp} 
\begin{equation}\label{eq:hyperbolicity}
 \mathcal{F}>0,\qquad\mathcal{G}_{\rm ax}>0,\qquad\mathcal{H}>0,\qquad
 \frac{c_{0,r}^2}{AB}>0,\qquad c_{\rm pol,\Omega}^2>0 .
\end{equation}
We check these inequalities by evaluating the exterior radial minima (and maxima of the squared  speeds) on a radial grid of $499$ points clustered near the horizon. Also, we assess radial stability separately by solving the $\ell=0$ perturbation equation~\cite{Blazquez-Salcedo:2018jnn}.

\begin{figure}[!htbp]
\centering
\subfigure[\enspace$b=6$]{\includegraphics[width=.485\textwidth]{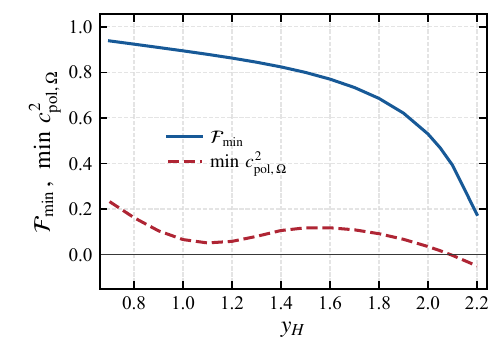}\label{fig:criteria:b6}}%
\hfill
\subfigure[\enspace$b=53.43$]{\includegraphics[width=.485\textwidth]{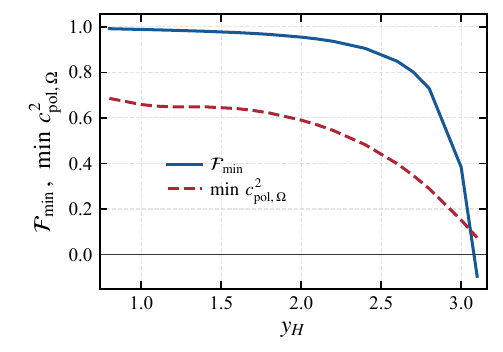}\label{fig:criteria:b53}}%
\caption{Radial minima of $\mathcal{F}$ (blue solid) and $c_{\rm pol,\Omega}^2$ (red dashed) as functions of $y_H$ for (a) $b=6$ and (b) $b=53.43$. The horizontal lines represent zero.}\label{fig:criteria}
\end{figure}

Figure~\ref{fig:criteria} compares the radial minima of $\mathcal{F}$ and $c_{\rm pol,\Omega}^2$ for $b=6$ and $b=53.43$ cases.
For $b=6$, the minimum squared polar angular speed changes sign between $y_H=2.05$ and $2.10$, while $\mathcal{F}$ remains positive throughout the exterior.
At $b=53.43$, the axial coefficient $\mathcal{F}$ changes sign first.  As $y_H$ increases from $3.0$ to $3.1$, $\mathcal{F}_{\min}=\min_{r>r_H}\mathcal{F}$ decreases from $0.384$ to $-0.095$, while $\min_{r>r_H}c_{\rm pol,\Omega}^2$ decreases from $0.151$ to $0.074$.

\begin{figure}[!htbp]
\centering
\includegraphics[width=.70\textwidth]{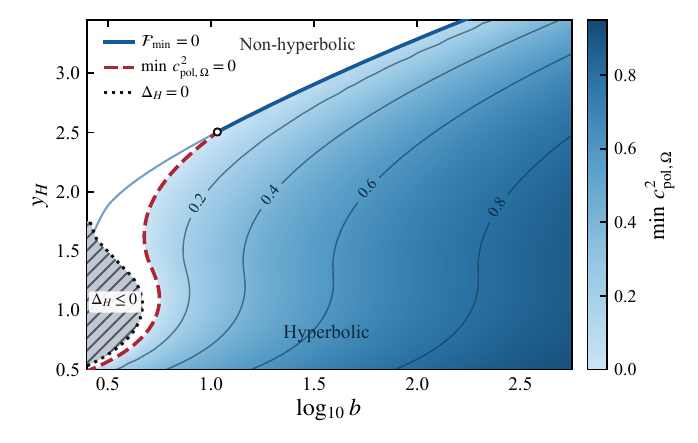}%
\caption{Existence and hyperbolicity diagram in the $(\log_{10} b,y_H)$ plane. Blue shading and labeled contours show $\min_{r>r_H}c_{\rm pol,\Omega}^2$ in the hyperbolic domain [Eq.~\eqref{eq:hyperbolicity}], white denotes non-hyperbolic backgrounds with $\Delta_H>0$, and the hatched region denotes a violation of horizon regularity ($\Delta_H\le0$) [Eq.~\eqref{eq:horizonreg}]. Red dashed, blue solid, and black dotted curves denote $\min_{r>r_H}c_{\rm pol,\Omega}^2=0$, $\mathcal{F}_{\min}=0$, and $\Delta_H=0$, respectively, with the open circle marking the intersection of the axial and polar hyperbolicity boundaries.}\label{fig:domain}
\end{figure}

\FloatBarrier
Figure~\ref{fig:domain} shows  the existence and hyperbolicity boundaries in the $(\log_{10} b,y_H)$ plane over $0.40\le\log_{10}b\le2.75$ and $0.50\le y_H\le3.45$, when using a uniform $48\times32$ grid and locating the boundary zeros by bisection.
The region excluded by horizon regularity  [$\Delta_H\le0$,~\eqref{eq:horizonreg}] extends up to $\log_{10}b_\Delta\simeq0.668$ ($b_\Delta\simeq4.65$, $y_H\simeq1.05$). For $b>b_\Delta$, one finds  $\Delta_H>0$ for the $n=0$ branch.
Throughout the whole domain, $\mathcal{G}_{\rm ax}$, $\mathcal{H}$, and $c_{0,r}^2/(AB)$ remain positive wherever $\mathcal{F}_{\min}>0$ and $\min_{r>r_H}c_{\rm pol,\Omega}^2>0$.  These two conditions therefore determine the hyperbolicity boundary.
The polar hyperbolicity boundary of $\min_{r>r_H}c_{\rm pol,\Omega}^2=0$ encloses the entire $\Delta_H\le0$ region, extending outward to $\log_{10}b\simeq0.750$ ($b\simeq5.63$) near $y_H\simeq1.10$, where $\Delta_H$ reaches its minimum along constant-$b$. It then rises to intersect the axial boundary $\mathcal{F}_{\min}=0$ at $(\log_{10}b_\times,y_\times)\simeq(1.031,2.504)$ ($b_\times\simeq10.7$).
Below $b_\times$, $\min_{r>r_H}c_{\rm pol,\Omega}^2$ turns negative first (with the thinner blue curve showing the continuation of $\mathcal{F}_{\min}=0$ inside the non-hyperbolic region).  Above $b_\times$, $\mathcal{F}_{\min}$ changes sign first and sets an upper hyperbolicity boundary that rises smoothly with $b$, reaching $y_H\simeq3.80$ at $\log_{10}b=2.75$.
The hyperbolic domain is thus included  within the domain of existence ($\Delta_H>0$).

\FloatBarrier

\subsection{QNMs  calculation}\label{sec:qnm_methods}

To compute the QNMs, we impose purely ingoing waves at the horizon and purely outgoing waves at infinity.
With the time normalization in Eq.~\eqref{eq:bgbc}, the surface gravity $\kappa_H=\sqrt{A'(r_H)B'(r_H)}/2$ sets the ingoing exponent at the horizon.
For the time dependence $e^{-\ii\omega t}$, the asymptotic behaviors are
\begin{equation}\label{eq:qbc}
 (r/r_H-1)^{-\ii\omega/(2\kappa_H)}\quad (r\to r_H),\qquad
 e^{\ii\omega r}(r/r_H)^{2\ii M\omega}\quad (r\to\infty).
\end{equation}
We factor out these asymptotic behaviors and the powers of $r$ and $r-r_H$ being appropriate for each perturbation function, and compactify the radial interval via $z=1-r_H/r$ to obtain
\begin{align}
 W&=e^{\ii\omega r}(1-z)^{-1-2\ii M\omega}z^{-\ii\omega/(2\kappa_H)}
        \widehat W(z),\label{eq:psfactor_ax}\\
 U_j&=e^{\ii\omega r}(1-z)^{p_j-2\ii M\omega}z^{h_j-\ii\omega/(2\kappa_H)}
        \widehat U_j(z),\label{eq:psfactor_pol}
\end{align}
where $r=r_H/(1-z)$, $U_j$ runs over $(H_0,H_1,H_2,K,\chi)$ in this order,
 $(p_j)=(-1,-1,-1,0,1)$, and $(h_j)=(-1,-1,-1,0,0)$.
In the pseudospectral (PS) calculation, the regular radial functions $\widehat W$ and $\widehat U_j$ are evaluated at $N$ Gauss--Chebyshev collocation nodes~\cite{Boyd2001,Jansen:2017oag}
\begin{equation}\label{eq:cheb_nodes}
 z_k=\frac12\left[1-\cos\frac{(2k-1)\pi}{2N}\right],\qquad k=1,\ldots,N.
\end{equation}

To evaluate the background coefficients beyond the outer numerical integration radius, we match the static solution to its asymptotic $1/r$ expansion through $\mathcal{O}(r^{-8})$.
For nonzero $\omega$, the $tr$, $ti$, $ri$, trace-free angular, and scalar equations are imposed at the polar collocation nodes  with the $ri$ equation replaced by the $rr$-constraint at the node nearest $z=1/2$.
All five polar perturbation functions are retained, and the frequencies and eigenvectors are refined by a least-squares Newton iteration.

For two modes of the same $\ell$ and parity, the dimensionless mean frequency and discriminant are defined as
\begin{equation}\label{eq:disc}
 \mathcal S=\frac{M}{2}(\omega_1+\omega_2),\qquad
 D=M^2(\omega_1-\omega_2)^2,
\end{equation}
which are invariant under mode interchange.
A simple zero of $D$ in the two real parameters satisfies
\begin{equation}\label{eq:ep_jacobian}
 \mathrm{Re}\,D=\mathrm{Im}\,D=0,\qquad
 \mathcal J=\det\!\left[\frac{\partial(\mathrm{Re}\,D,\mathrm{Im}\,D)}
 {\partial(\log_{10}b,y_H)}\right]\ne0.
\end{equation}
Since $M/\lambda$ and $r_H/\lambda$ vary monotonically with $y_H$ along each constant-$b$ branch, $(\log_{10}b,y_H)$ is smoothly equivalent to $(b,M/\lambda)$ or $(b,r_H/\lambda)$.
For the fundamental mode and its first overtone, we solve $\mathrm{Re}\,D=\mathrm{Im}\,D=0$ by adopting  damped Newton iteration to a tolerance $|D|<10^{-6}$.
At a zero of $D$, the two modes coalesce at the frequency $\omega_{\rm EP}$ with $\mathcal{S}=M\omega_{\rm EP}$.

For direct integration (DI), we rewrite the axial equation~\eqref{eq:Weq} as two first-order equations and use the polar constraints to reduce the polar coupled system to four first-order equations.
Integrating from both boundaries to a common matching radius yields the matching determinant $\mathcal W(\zeta)$ at $\zeta=M\omega$, whose zeros give the QNM frequencies.
For a counterclockwise circular contour $\Gamma$ centered at the PS value of $\mathcal {S}$, the argument principle yields the contour integrals
\begin{equation}\label{eq:argprinciple}
 s_k=\frac{1}{2\pi\ii}\oint_\Gamma
 \zeta^k\,\frac{d\log\mathcal W}{d\zeta}\,d\zeta,\qquad k=0,1,2.
\end{equation}
When $s_0=2$, the contour encloses two roots counted with multiplicity  with mean frequency and discriminant
\begin{equation}\label{eq:moments}
\mathcal {S_{\rm DI}}=\frac{s_1}{2},\qquad D_{\rm DI}=2s_2-s_1^2 .
\end{equation}
For the fundamental mode and first overtone, we evaluate these integrals at the PS parameter using a contour of radius $0.015$ with $40$ equally spaced points in the axial sector and radius $0.012$ with $36$ points in the polar sector.
\begin{table}[!htbp]
\centering
\caption{Quadrupole frequencies $M\omega$ for $b=6$. The last two columns give the metric-led (polar, $g$) and scalar-led (polar, $\phi$) modes. In the last two rows, the second polar entry represents  the metric-led first overtone ($g^*$). The last $y_H=2.10$ solution is located  beyond the polar hyperbolicity boundary.}\label{tab:b6}
\footnotesize
\renewcommand{\arraystretch}{1.16}
\setlength{\tabcolsep}{3pt}
\begin{tabular}{@{}cccccccc@{}}
\hline\hline
$y_H$ & $r_H/\lambda$ & $M/\lambda$ & $Q_s/M$ & $\min c_{\rm pol,\Omega}^2$ & Axial & Polar ($g$) & Polar ($\phi$ or $g^*$) \\
\hline
$0.05$ & $1.1732$ & $0.5868$ & $0.018$ & $+0.916$ & $0.37367-0.08898\ii$ & $0.37366-0.08905\ii$ & $0.46626-0.09863\ii$ \\
$0.30$ & $1.1464$ & $0.5794$ & $0.108$ & $+0.590$ & $0.37356-0.08945\ii$ & $0.37289-0.09154\ii$ & $0.47363-0.09389\ii$ \\
$0.70$ & $1.0313$ & $0.5450$ & $0.240$ & $+0.233$ & $0.37313-0.09090\ii$ & $0.36745-0.09443\ii$ & $0.50923-0.08097\ii$ \\
$1.10$ & $0.8435$ & $0.4792$ & $0.367$ & $+0.051$ & $0.37869-0.08273\ii$ & $0.36094-0.09458\ii$ & $0.60676-0.07885\ii$ \\
$1.50$ & $0.6022$ & $0.3796$ & $0.521$ & $+0.117$ & $0.41424-0.07466\ii$ & $0.33647-0.10042\ii$ & $0.91497-0.19487\ii$ \\
$1.90$ & $0.3642$ & $0.2671$ & $0.701$ & $+0.067$ & $0.46708-0.08188\ii$ & $0.33137-0.07611\ii$ & $0.34572-0.20384\ii^{*}$ \\
$2.10$ & $0.2650$ & $0.2143$ & $0.783$ & $-0.003$ & $0.48699-0.07700\ii$ & $0.36472-0.09536\ii$ & $0.32569-0.14914\ii^{*}$ \\
\hline\hline
\end{tabular}
\end{table}
\FloatBarrier

Table~\ref{tab:b6} lists the axial and polar quadrupole frequencies for the $b=6$ case studied in Refs.~\cite{Doneva:2017bvd,Blazquez-Salcedo:2020rhf,Blazquez-Salcedo:2020caw}.
Near the bifurcation, the axial and metric-led (polar) frequencies approach the Schwarzschild value of $M\omega=0.37367-0.08896\ii$.
The scalar-led (polar) mode has a different limit because the curvature term in Eq.~\eqref{eq:zero} persists at $\phi=0$.
As $y_H$ increases from $1/\sqrt{2}$, $f_{\phi\phi}=(1-2y^2)e^{-y^2}$ turns negative near the horizon and raises the scalar effective potential.  The scalar-led (polar) fundamental mode shifts to higher oscillation frequencies and larger damping rates, reaching $M\omega=1.731-0.485\ii$ at $y_H=1.90$.
At $y_H=0.70$, $1.10$, and $1.50$, the relative difference between PS and DI for the axial fundamental mode is at most $5.3\times10^{-6}\%$.
In the last two rows of Table~\ref{tab:b6}, we observe that  the metric-led (polar) fundamental mode and the  first overtone are the least-damped quadrupole modes. They approach each other between $y_H=1.90$ and $2.10$, but $c_{\rm pol,\Omega}^2$ changes sign before they coalesce.

\section{Gravitational exceptional points and ringdown dynamics}\label{sec:results}
\subsection{Mode coalescence and black hole backgrounds}\label{sec:spectra_eps}

\begin{figure}[!htbp]
\centering
\subfigure[\enspace real part]{\includegraphics[width=.327\textwidth]{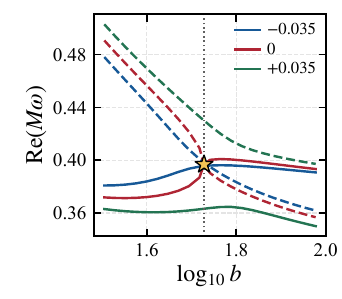}\label{fig:ax_l2:real}}%
\hfill
\subfigure[\enspace imaginary part]{\includegraphics[width=.327\textwidth]{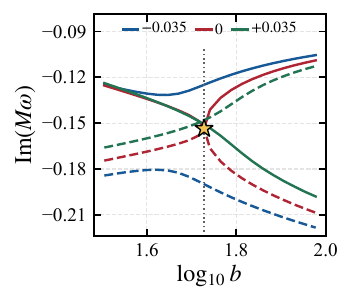}\label{fig:ax_l2:imag}}%
\hfill
\subfigure[\enspace complex plane]{\includegraphics[width=.327\textwidth]{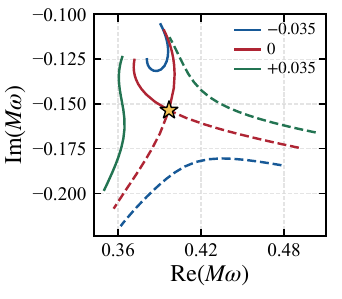}\label{fig:ax_l2:plane}}%
\caption{Axial $\ell=2$ frequencies for $32\le b\le95$. Real part (a), imaginary part (b) and complex trajectories (c).  The star marks the appearance of axial $\ell=2$ EP at $(b_{\rm EP},y_{\rm EP})=(53.4686,2.3825)$. The legend entries indicate $y_H-y_{\rm EP}$. Solid and dashed curves distinguish the two modes, while the vertical dotted lines mark $b_{\rm EP}$.}\label{fig:ax_l2}
\end{figure}

Varying $b$ and $y_H$ independently, we track the fundamental mode and its first overtone in the axial $\ell=2$ and $\ell=3$ sectors.
For the axial quadrupole ($\ell=2$), Fig.~\ref{fig:ax_l2} shows the transition from a crossing of the real parts of frequencies to a crossing of the damping rates as $y_H$ increases.
Solving Eq.~\eqref{eq:ep_jacobian} leads to a location of the axial $\ell=2$ EP at
\begin{equation}\label{eq:ep_ax_l2}
 b_{\rm EP}=53.468620,\qquad y_{\rm EP}=2.382515,\qquad
 M\omega_{\rm EP}=0.396834-0.153552\ii 
\end{equation}
with $|D|=8.41\times10^{-7}$ and $\mathcal J=-0.00515$.

\begin{figure}[!htbp]
\centering
\subfigure[\enspace real part]{\includegraphics[width=.327\textwidth]{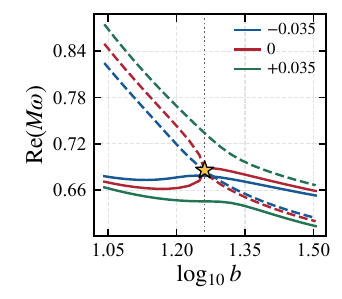}\label{fig:ax_l3:real}}%
\hfill
\subfigure[\enspace imaginary part]{\includegraphics[width=.327\textwidth]{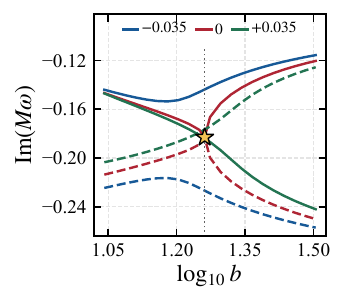}\label{fig:ax_l3:imag}}%
\hfill
\subfigure[\enspace complex plane]{\includegraphics[width=.327\textwidth]{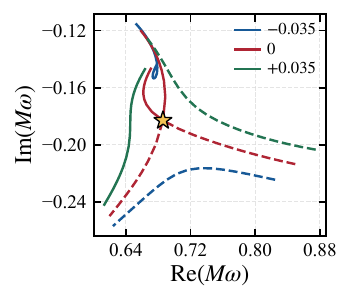}\label{fig:ax_l3:plane}}%
\caption{Axial $\ell=3$ frequencies for $11\le b\le32$. Panels (a) and (b) give the real and imaginary parts, and (c) gives the trajectories in the complex plane. The line styles and legend entries follow Fig.~\ref{fig:ax_l2}. The star marks the axial $\ell=3$ EP at $(b_{\rm EP},y_{\rm EP})=(18.2600,2.0781)$ and the vertical dotted lines denote $b_{\rm EP}$.}\label{fig:ax_l3}
\end{figure}

For the axial octupole ($\ell=3$), the EP occurs at smaller $b$ and $y_H$,
\begin{equation}\label{eq:ep_ax_l3}
 b_{\rm EP}=18.260037,\qquad y_{\rm EP}=2.078101,\qquad
 M\omega_{\rm EP}=0.685855-0.182970\ii .
\end{equation}
At this EP, one has $|D|=8.23\times10^{-7}$ and $\mathcal J=-0.01685$.
In Fig.~\ref{fig:ax_l3}, we observe that  the real parts cross at $y_H=y_{\rm EP}-0.035$, while  the damping rates cross at $y_H=y_{\rm EP}+0.035$.
The two trajectories coalesce in the complex frequency plane at $y_H=y_{\rm EP}$.
For the two axial EPs, varying the collocation order over $N=36\text{--}48$ shifts \Veleven{$\mathcal S$} by at most $5.0\times10^{-6}$ for $\ell=2$ and $8.1\times10^{-7}$ for $\ell=3$.

\FloatBarrier

\begin{figure}[!htbp]
\centering
\subfigure[\enspace zero contours]{\includegraphics[width=.327\textwidth]{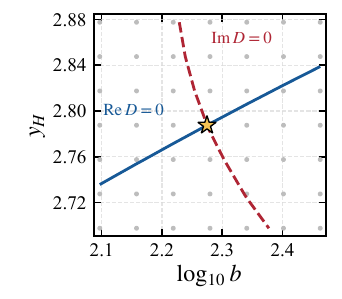}\label{fig:pol_ep:contours}}%
\hfill
\subfigure[\enspace real part]{\includegraphics[width=.327\textwidth]{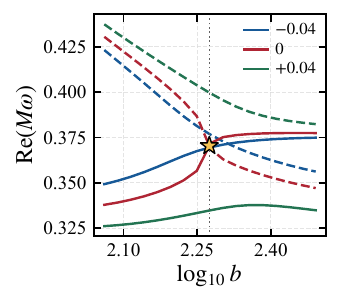}\label{fig:pol_ep:real}}%
\hfill
\subfigure[\enspace imaginary part]{\includegraphics[width=.327\textwidth]{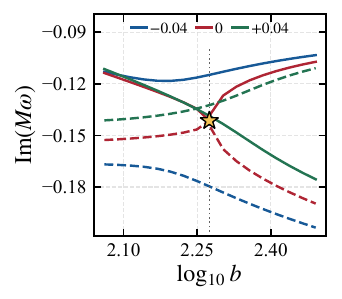}\label{fig:pol_ep:imag}}%
\caption{Polar quadrupole ($\ell=2$) frequencies near the polar $\ell=2$ EP at $(b_{\rm EP},y_{\rm EP})=(188.2265,2.7875)$ (star). Panel (a) shows the solid blue $\mathrm{Re}\,D=0$ and dashed red $\mathrm{Im}\,D=0$ contours. Panels (b) and (c) show the real and imaginary parts for $115\le b\le310$. The legend entries describe $y_H-y_{\rm EP}$. Solid and dashed curves distinguish two modes and the vertical dotted lines mark $b_{\rm EP}$.}\label{fig:pol_ep}
\end{figure}

In the polar sector, we quantify the mixing of metric and scalar perturbations by the scalar weight, defined as the squared norm of  scalar component divided by that of the full eigenvector in the five rescaled functions in  Eq.~\eqref{eq:psfactor_pol} on the collocation grid.
For the polar quadrupole ($\ell=2$), the transverse intersection of $\mathrm{Re}\,D=0$ and $\mathrm{Im}\,D=0$ in Fig.~\ref{fig:pol_ep:contours}  locates the EP at
\begin{equation}\label{eq:ep_pol_l2}
 b_{\rm EP}=188.226531,\qquad y_{\rm EP}=2.787513,\qquad
 M\omega_{\rm EP}=0.370422-0.141449\ii ,
\end{equation}
with $|D|=4.38\times10^{-7}$, $\mathcal J=-0.00353$ and a scalar weight of $6.9\%$.
Figures~\ref{fig:pol_ep:real} and \ref{fig:pol_ep:imag} show the transition from a crossing of the real parts to a crossing of the damping rates across $y_{\rm EP}$. Here, the mean frequency $\mathcal{S}$ at $N=80$ changes by less than $1.6\times10^{-6}$ at $N=64$ or $96$.
For the $b=6$ case, the scalar-led (polar) quadrupole fundamental mode shifts to higher oscillation frequencies and remains separated from the coalescing metric-led pair.

\begin{figure}[!htbp]
\centering
\subfigure[\enspace zero contours]{\includegraphics[width=.327\textwidth]{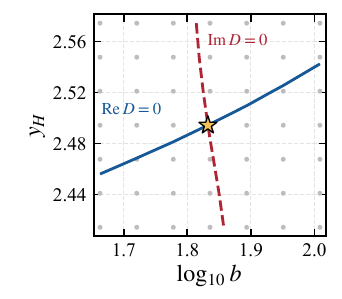}\label{fig:pol_l3_ep:contours}}%
\hfill
\subfigure[\enspace real part]{\includegraphics[width=.327\textwidth]{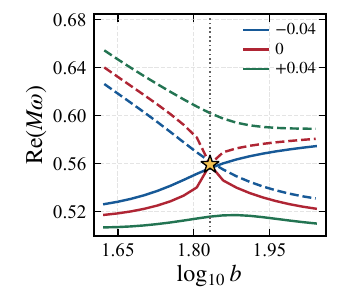}\label{fig:pol_l3_ep:real}}%
\hfill
\subfigure[\enspace imaginary part]{\includegraphics[width=.327\textwidth]{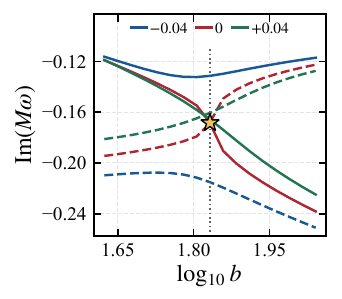}\label{fig:pol_l3_ep:imag}}%
\caption{Polar octupole ($\ell=3$) frequencies near the polar $\ell=3$ EP at $(b_{\rm EP},y_{\rm EP})=(67.9696,2.4943)$ (star). In (a) the solid blue and dashed red curves give $\mathrm{Re}\,D=0$ and $\mathrm{Im}\,D=0$ on the $7\times7$ grid indicated by dots. Panels (b) and (c) show the real and imaginary parts for $42\le b\le110$. The line styles and legend entries follow Fig.~\ref{fig:pol_ep}.}\label{fig:pol_l3_ep}
\end{figure}

For the polar octupole ($\ell=3$), tracking the modes continuously from small $y_H$ confirms that the two coalescing branches originate from the Schwarzschild gravitational fundamental mode ($M\omega=0.59944-0.09270\ii$) and its first overtone ($0.58264-0.28130\ii$), while the scalar-led fundamental mode shifts to higher oscillation frequencies.
Figure~\ref{fig:pol_l3_ep:contours} shows the polar $\ell=3$ EP at smaller $b$ and $y_H$ as 
\begin{equation}\label{eq:ep_pol_l3}
 b_{\rm EP}=67.969567,\qquad y_{\rm EP}=2.494330,\qquad
 M\omega_{\rm EP}=0.559183-0.168422\ii 
\end{equation}
with $|D|=1.02\times10^{-7}$, $\mathcal J=-0.01468$ and a scalar weight of $31.8\%$.
Figures~\ref{fig:pol_l3_ep:real} and \ref{fig:pol_l3_ep:imag} indicate  the interchange between real-part and damping-rate crossings across $y_{\rm EP}$.
Relative to $N=80$, the mean frequency $\mathcal{S}$ shifts by $3.0\times10^{-6}$ at $N=64$ and $1.8\times10^{-4}$ at $N=96$, while the scalar weight remains $31.8\%$ across all three orders.
At this stage we point out that the scalar coupling ratio $b_{\rm EP}(\ell=2)/b_{\rm EP}(\ell=3)=2.77$ in the polar sector is close to the axial ratio $2.93$.

\begin{figure}[!hb]
\centering
\subfigure[\enspace effective potential]{\includegraphics[width=.4\textwidth]{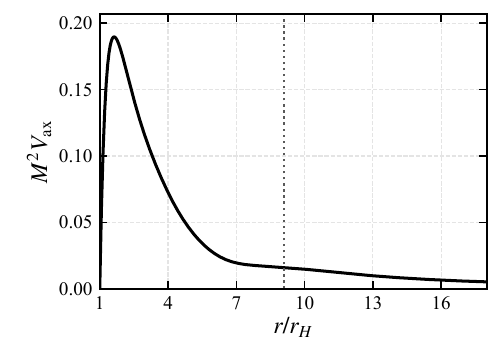}\label{fig:far_shell:potential2}}%
\hfill
\subfigure[\enspace frequency trajectories]{\includegraphics[width=.4\textwidth]{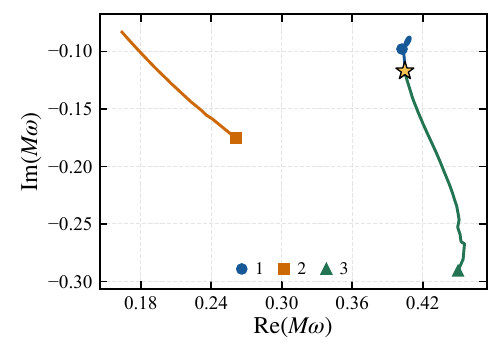}\label{fig:far_shell:frequencies2}}%
\caption{Axial effective potential and QNM frequencies for $\ell=2$ at $b=226.7360$. The dotted line in (a) marks the minimum of $\mathcal{F}$ at $y_H=3.1380$. In (b), the symbols represent the frequencies at the starting value $y_H=2.70$. The numbers label the modes by increasing initial damping  and the star marks the coalescent mean frequency.}\label{fig:far_shell}
\end{figure}

\begin{figure}[!htb]
\centering
\subfigure[\enspace effective potential]{\includegraphics[width=.4\textwidth]{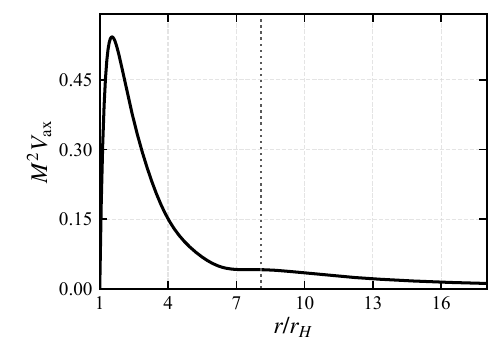}\label{fig:far_shell:potential3}}%
\hfill
\subfigure[\enspace frequency trajectories]{\includegraphics[width=.4\textwidth]{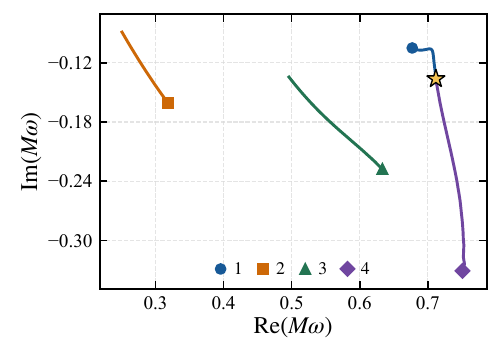}\label{fig:far_shell:frequencies3}}%
\caption{Axial effective potential and QNM frequencies for $\ell=3$ at $b=125.7225$. The dotted line in (a) marks the minimum of $\mathcal{F}$ at $y_H=3.1036$. In (b), the symbols show  the frequencies at the starting value $y_H=2.85$. The numbers label the modes by increasing initial damping, and the star notes the coalescent mean frequency.}\label{fig:far_shell_l3}
\end{figure}

Two additional axial coalescences involving higher overtones occur at larger $y_H$, at $b=226.7360$ for $\ell=2$ and $b=125.7225$ for $\ell=3$.
As are shown in Figs.~\ref{fig:far_shell:potential2} and \ref{fig:far_shell:potential3}, we observe that each axial effective potential forms a single barrier with its maximum at $r/r_H=1.63$ for $\ell=2$ and $1.54$ for $\ell=3$, whereas the minima of $\mathcal{F}$ lie much farther out at $r/r_H=9.08$ and $8.09$, respectively.
We match the roots at $N=72$ and $88$ and track them in Figs.~\ref{fig:far_shell:frequencies2} and \ref{fig:far_shell:frequencies3} when using the frequency separation and the overlap of successive $N=88$ eigenvectors.
Ordering the modes by increasing damping rate at the starting $y_H$ provides  the coalescing pairs $(n_1,n_2)=(0,2)$ for $\ell=2$ and $(0,3)$ for $\ell=3$.
The second $\ell=2$ trajectory moves toward smaller oscillation frequency and weaker damping.

\FloatBarrier
We are in a position to cross-check all six coalescing mode pairs by DI at two background discretization orders, increasing the Chebyshev degree of the background from $96$ to $128$ and the order of the boundary expansions from $10$ to $12$.
Table~\ref{tab:eps} compares the higher-order DI results with the PS mean frequencies.
Across all six cases, the DI contour encloses two roots ($s_0=2$) at both discretization orders.
At the higher order, $\mathcal{S_{\rm DI}}$ agrees with $\mathcal {S_{\rm PS}}$ to within $0.002\%$ for the axial and polar $\ell=3$ modes and $0.013\%$ for the polar $\ell=2$ EP (compared with $0.008\%$ and $0.067\%$, respectively, at the lower order), confirming the convergence of both methods.

\begin{table}[!htb]
\centering
\caption{Mean frequencies of the six coalescing gravitational mode pairs obtained by PS and DI at the same $(b,y_H)$. The last column gives $100|\mathcal S_{\rm DI}-\mathcal S_{\rm PS}|/|\mathcal S_{\rm PS}|$ in percent. Each DI contour encloses two roots ($s_0=2$). For two higher-overtone axial pairs, $(n_1,n_2)$ orders the modes by increasing damping rate at the starting $y_H$ of Figs.~\ref{fig:far_shell} and \ref{fig:far_shell_l3}.}\label{tab:eps}
\footnotesize
\renewcommand{\arraystretch}{1.16}
\setlength{\tabcolsep}{3pt}
\begin{tabular}{@{}ccccccccc@{}}
\hline\hline
Sector & $\ell$ & $(n_1,n_2)$ & $b$ & $y_H$ &$\mathcal S_{\rm PS}$ & $\mathcal S_{\rm DI}$ & $|D_{\rm DI}|$ & Diff. \\
\hline
Axial & $3$ & $(0,1)$ & $18.2600$ & $2.07810$ & $0.685855-0.182970\ii$ & $0.685853-0.182970\ii$ & $7.3\times 10^{-7}$ & $0.0003\%$ \\
Axial & $2$ & $(0,1)$ & $53.4686$ & $2.38251$ & $0.396834-0.153552\ii$ & $0.396835-0.153545\ii$ & $8.7\times 10^{-8}$ & $0.0016\%$ \\
Polar & $3$ & $(0,1)$ & $67.9696$ & $2.49433$ & $0.559183-0.168422\ii$ & $0.559186-0.168422\ii$ & $1.4\times 10^{-7}$ & $0.0005\%$ \\
Polar & $2$ & $(0,1)$ & $188.2265$ & $2.78751$ & $0.370422-0.141449\ii$ & $0.370472-0.141462\ii$ & $7.8\times 10^{-6}$ & $0.0132\%$ \\
Axial & $3$ & $(0,3)$ & $125.7225$ & $3.10360$ & $0.711972-0.136296\ii$ & $0.711970-0.136295\ii$ & $5.1\times 10^{-7}$ & $0.0004\%$ \\
Axial & $2$ & $(0,2)$ & $226.7360$ & $3.13797$ & $0.404806-0.117066\ii$ & $0.404803-0.117067\ii$ & $8.8\times 10^{-8}$ & $0.0007\%$ \\
\hline\hline
\end{tabular}
\end{table}

\begin{figure}[!htbp]
\centering
\includegraphics[width=.54\textwidth]{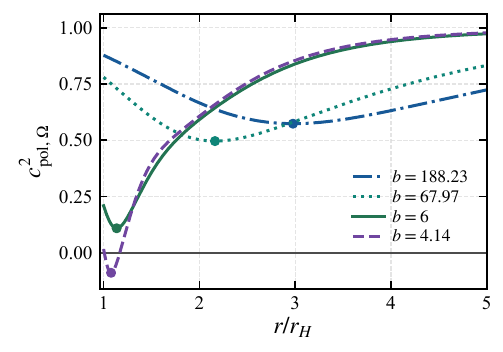}%
\caption{Smaller squared polar angular  speed $c_{\rm pol,\Omega}^2$ for the polar $\ell=2$ EP at $(b,y_H)=(188.23,2.788)$ (blue dash-dotted), the polar $\ell=3$ EP at $(67.97,2.494)$ (teal dotted), the $b=6$ solution at $y_H=1.70$ (green solid), and the inner polar pair at $(4.14,1.627)$ (purple dashed). Dots denote the radial minima, and the horizontal line marks zero.}\label{fig:polar_speed}
\end{figure}

\FloatBarrier
At smaller $b$, a polar quadrupole coalescence labeled the inner polar pair appearing in Fig.~\ref{fig:ep_locations} occurs near $(b,y_H)=(4.1404,1.627)$ with $\Veleven{\mathcal S}=0.31501-0.14299\ii$.  At both $N=64$ and $80$, its scalar weight is $13.7\%$ and $|D|\simeq3.1\times10^{-6}$.
Figure~\ref{fig:polar_speed} compares the radial profile of $c_{\rm pol,\Omega}^2$ for this inner polar pair, the polar $\ell=3$ EP at $b=67.97$, the polar $\ell=2$ EP at $b=188.23$, and the $b=6$ solution at $y_H=1.70$.
For the inner pair at $b=4.14$, the smaller squared polar angular  speed reaches $-0.089$ at $r/r_H=1.08$, showing a violation of  Eq.~\eqref{eq:hyperbolicity} clearly,  while the minimum of the axial coefficient is given by $\mathcal{F}_{\min}=0.634$.
At the polar $\ell=3$ and $\ell=2$ EPs, the minima of $c_{\rm pol,\Omega}^2$ occur farther from the horizon  at $r/r_H=2.16$ and $2.98$, respectively, with positive values $0.496$ and $0.574$.
\begin{table}[!htbp]
\centering
\caption{Static solutions and radial minima of the propagation coefficients for six hyperbolic coalescing mode pairs in Table~\ref{tab:eps} and the inner polar pair at $(4.1404,1.627)$. The radius $r_{\min}$ refers to the minimum of $\mathcal{F}$. The last column indicates the fundamental radial ($\ell=0$) mode for the hyperbolic solutions.}\label{tab:stability}
\footnotesize
\renewcommand{\arraystretch}{1.2}
\setlength{\tabcolsep}{2.4pt}
\begin{tabular}{@{}ccccccccccc@{}}
\hline\hline
Sector ($\ell;\,n_1,n_2$) & $\phi_H$ & $M/\lambda$ & $Q_s/M$ & $\Delta_H$ & $\mathcal{F}_{\min}$ & $r_{\min}/r_H$ & $\min c_{\rm ax,\Omega}^2$ & $\min\frac{c_{0,r}^2}{AB}$ & $\min c_{\rm pol,\Omega}^2$ & $M\omega_{\ell=0}$ \\
\hline
Axial ($3;\,0,1$) & $0.4863$ & $0.1592$ & $0.686$ & $0.789$ & $0.845$ & $2.79$ & $0.920$ & $0.971$ & $+0.352$ & $0.5393-0.2278\ii$ \\
Axial ($2;\,0,1$) & $0.3258$ & $0.0838$ & $0.660$ & $0.942$ & $0.909$ & $3.83$ & $0.931$ & $0.992$ & $+0.489$ & $0.5194-0.1601\ii$ \\
Polar ($3;\,0,1$) & $0.3025$ & $0.0664$ & $0.681$ & $0.959$ & $0.910$ & $4.27$ & $0.926$ & $0.993$ & $+0.496$ & $0.5269-0.1476\ii$ \\
Polar ($2;\,0,1$) & $0.2032$ & $0.0332$ & $0.641$ & $0.989$ & $0.938$ & $6.09$ & $0.938$ & $0.998$ & $+0.574$ & $0.5021-0.1134\ii$ \\
Axial ($3;\,0,3$) & $0.2768$ & $0.0159$ & $1.052$ & $0.987$ & $0.741$ & $8.09$ & $0.756$ & $0.972$ & $+0.311$ & $0.5750-0.0935\ii$ \\
Axial ($2;\,0,2$) & $0.2084$ & $0.0138$ & $0.912$ & $0.993$ & $0.860$ & $9.08$ & $0.851$ & $0.991$ & $+0.433$ & $0.5132-0.0974\ii$ \\
\hline
Inner polar ($2$) & $0.7994$ & $0.3900$ & $0.576$ & $0.123$ & $0.634$ & $1.71$ & $0.968$ & $0.727$ & $-0.089$ & --- \\
\hline\hline
\end{tabular}
\end{table}

Table~\ref{tab:stability} summarizes the background parameters and radial minima of the propagation coefficients for all seven coalescing mode pairs, together with the fundamental radial ($\ell=0$) frequencies on the six hyperbolic backgrounds.
On all six hyperbolic backgrounds, we note that the radial ($\ell=0$) mode is linearly stable with damped fundamental modes ($\mathrm{Im}\,\omega_{\ell=0}<0$) converged across $N=48$, $64$, and $80$.
In the search over $|M\omega|<1$, we find no such modes with $\mathrm{Im}\,\omega>0$ in the axial $\ell=2,3$ as well as  polar $\ell=2$ sectors on any of the four $(0,1)$ EP backgrounds and  in the polar $\ell=3$ sector at the polar $\ell=3$ EP.

Outside the horizon, superluminal propagation occurs on all four $(0,1)$ EP backgrounds, as was shown in other strongly scalarized EsGB black holes~\cite{Ripley:2019aqj,Minamitsuji:2024twp}.
Ordered by increasing $b$ across the axial $\ell=3$ ($18.26$), axial $\ell=2$ ($53.47$), polar $\ell=3$ ($67.97$), and polar $\ell=2$ ($188.23$) EPs, the exterior maxima of the squared speeds are $\max(\mathcal{G}_{\rm ax}/\mathcal{F})=1.219$, $1.113$, $1.110$, and $1.071$; $\max c_{\rm ax,\Omega}^2=1.059$, $1.015$, $1.011$, and $1.003$; $\max[c_{0,r}^2/(AB)]=1.048$, $1.019$, $1.019$, and $1.010$; and $\max c_{\rm pol,\Omega+}^2=2.729$, $1.963$, $1.921$, and $1.666$ (compared with $16.95$ on the non-hyperbolic inner polar background at $b=4.14$).
Each maximum  speed decreases monotonically with $b$ across these four backgrounds.

\begin{figure}[!htbp]
\centering
\subfigure[\enspace axial]{\includegraphics[width=.485\textwidth]{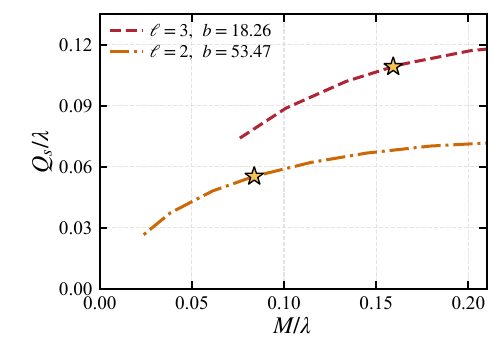}\label{fig:ep_charges:ax}}%
\hfill
\subfigure[\enspace polar]{\includegraphics[width=.485\textwidth]{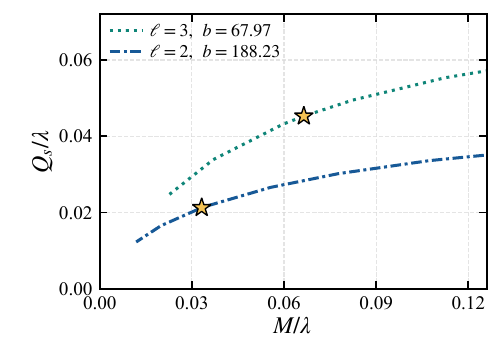}\label{fig:ep_charges:pol}}%
\caption{Scalar charge $Q_s/\lambda$ versus mass $M/\lambda$ including  the four $(0,1)$ EPs  (stars). (a) axial sector ($b=18.26$ for $\ell=3$ and $b=53.47$ for $\ell=2$) and (b) polar sector ($b=67.97$ for $\ell=3$ and $b=188.23$ for $\ell=2$).}\label{fig:ep_charges}
\end{figure}

\begin{figure}[!htbp]
\centering
\includegraphics[width=.62\textwidth]{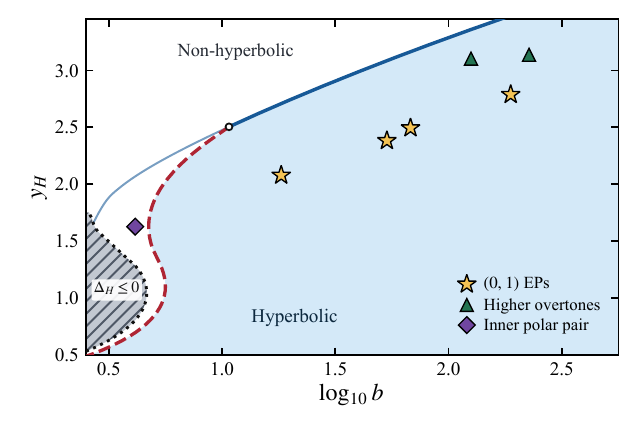}%
\caption{Locations of coalescing gravitational mode pairs in the $(\log_{10}b,y_H)$ existence and hyperbolicity diagram. From left to right, stars mark the axial $\ell=3$, axial $\ell=2$, polar $\ell=3$, and polar $\ell=2$ $(0,1)$ EPs, while  triangles denote the higher-overtone axial $\ell=3$ and $\ell=2$ pairs.  The diamond denotes the inner polar pair. The blue hyperbolic domain, white non-hyperbolic region, hatched $\Delta_H\le0$ region, and boundary curves were explained in Fig.~\ref{fig:domain}.}\label{fig:ep_locations}
\end{figure}

Figure~\ref{fig:ep_charges} shows the locations of the four $(0,1)$ EPs on their respective scalarized branches, separated into the axial [Fig.~\ref{fig:ep_charges:ax}] and polar [Fig.~\ref{fig:ep_charges:pol}] sectors.
In the axial sector, $(M/\lambda,\,r_H/\lambda,\,Q_s/\lambda)$ decreases from $(0.1592,\,0.2628,\,0.1092)$ at the $\ell=3$ EP ($b=18.26$) to $(0.0838,\,0.1505,\,0.0553)$ at the $\ell=2$ EP ($b=53.47$).
In the polar sector, it decreases further from $(0.0664,\,0.1202,\,0.0453)$ at the $\ell=3$ EP ($b=67.97$) to $(0.0332,\,0.0627,\,0.0213)$ at the $\ell=2$ EP ($b=188.23$).

In the $(\log_{10} b,y_H)$ plane (see Fig.~\ref{fig:ep_locations}), all four $(0,1)$ EPs lie well inside the hyperbolic domain, the two higher-overtone axial pairs at $y_H>3$ lie slightly below the $\mathcal{F}_{\min}=0$ boundary, while the inner polar pair is located  in the non-hyperbolic region between $\Delta_H=0$ and $\min_{r>r_H}c_{\rm pol,\Omega}^2=0$.

\begin{figure}[!htb]
\centering
\subfigure{\axialprofile[\axialprofilelegend{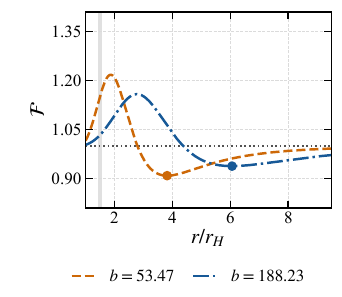}]{fig13a.pdf}\label{fig:profiles:coefficient}}%
\hfill
\subfigure{\axialprofile{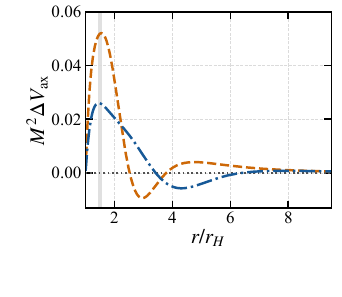}\label{fig:profiles:shift}}%
\hfill
\subfigure{\axialprofile{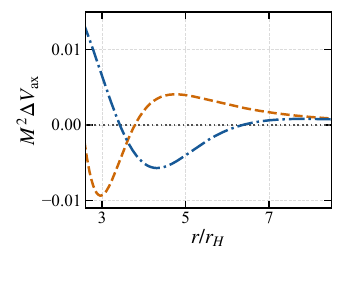}\label{fig:profiles:outer}}%
\caption{Radial profiles of $\mathcal{F}$ and $M^2\Delta V_{\rm ax}$ for $\ell=2$. Panel (a) shows $\mathcal{F}$, while (b) and (c) show $M^2\Delta V_{\rm ax}$, with (c) enlarging the outer region. The dashed curve gives the axial EP background ($b=53.47$), and the dash-dotted curve gives the polar EP background ($b=188.23$). Dots in (a) mark the minima of $\mathcal{F}$. The gray bands span the light-ring radii $1.45\lesssim r_{\rm LR}/r_H\lesssim1.58$, while the horizontal dotted lines give the Schwarzschild case.}\label{fig:profiles}
\end{figure}

\begin{figure}[!htb]
\centering
\subfigure{\axialprofile[\axialprofilelegend{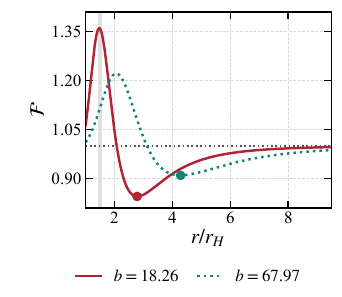}]{fig14a.pdf}\label{fig:profiles_l3:coefficient}}%
\hfill
\subfigure{\axialprofile{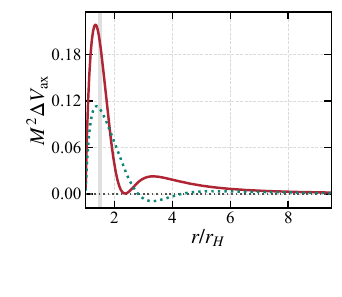}\label{fig:profiles_l3:shift}}%
\hfill
\subfigure{\axialprofile{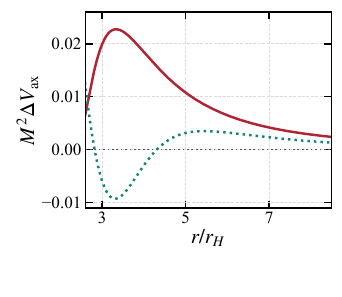}\label{fig:profiles_l3:outer}}%
\caption{Radial profiles of $\mathcal{F}$ and $M^2\Delta V_{\rm ax}$ for $\ell=3$. Panels (a)--(c) show the same quantities as described in Fig.~\ref{fig:profiles}. The solid curve gives the axial EP background ($b=18.26$), and the dotted curve gives the polar EP background ($b=67.97$). Dots in (a) mark the minima of $\mathcal{F}$. The gray bands span the light-ring radii $1.45\lesssim r_{\rm LR}/r_H\lesssim1.58$, while the horizontal dotted lines give the Schwarzschild one.}\label{fig:profiles_l3}
\end{figure}

\begin{figure}[!htbp]
\centering
\subfigure[\enspace$\mathcal{F}$ vs.\ $r/r_H$]{\includegraphics[width=.4\textwidth]{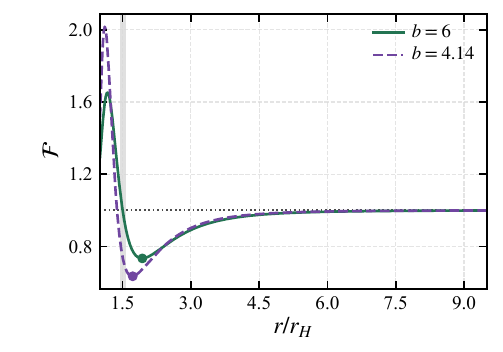}\label{fig:profiles_reference:coefficient}}%
\hfill
\subfigure[\enspace$M^2\Delta V_{\rm ax}$ vs.\ $r/r_H$]{\includegraphics[width=.4\textwidth]{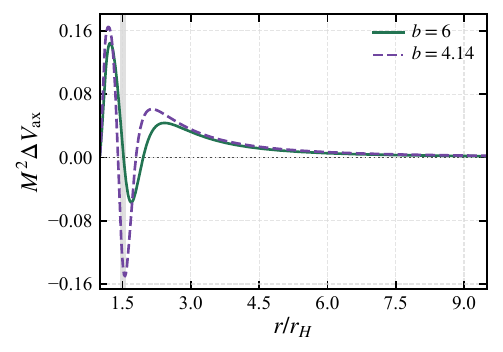}\label{fig:profiles_reference:shift}}%
\caption{Axial coefficient $\mathcal{F}$ (a) and quadrupole potential difference (b) at $(b,y_H)=(6,1.70)$ (green solid) and $(4.14,1.627)$ (purple dashed). Dots, dotted lines and the shaded interval have the same meanings as in Fig.~\ref{fig:profiles}.}\label{fig:profiles_reference}
\end{figure}

Here, we wish to point out locations of EPs when considering  the shape of their effective potentials. 
We compare the axial effective potential in Eq.~\eqref{eq:axpot} with the bald (Regge--Wheeler) potential in Eq.~\eqref{eq:RW} at the same mass and at equal distances in areal radius from the respective horizons.
Since the Schwarzschild horizon lies at $2M$, the potential difference is defined as
\begin{equation}\label{eq:potential_shift}
 \Delta V_{\rm ax}(r)=V_{\rm ax}(r)-V_{\rm RW}(r-r_H+2M).
\end{equation}
In Figs.~\ref{fig:profiles:coefficient} and \ref{fig:profiles_l3:coefficient}, the minimum of $\mathcal{F}$ shifts outward monotonically from $r/r_H\simeq2.79$ for the axial $\ell=3$ EP ($b=18.26$) to $3.83$ for axial $\ell=2$ ($b=53.47$), $4.27$ for polar $\ell=3$ ($b=67.97$), and $6.09$ for polar $\ell=2$ ($b=188.23$), whereas the circular null orbits (light rings) determined by $rA'=2A$ remain much closer to the horizon.
Figures~\ref{fig:profiles:shift} and \ref{fig:profiles_l3:shift} show that $M^2\Delta V_{\rm ax}$ has a primary positive peak near the light ring whose height decreases with $b$ within each multipole, followed by a shallow minimum near the minimum of $\mathcal{F}$.
In Figs.~\ref{fig:profiles:outer} and \ref{fig:profiles_l3:outer}, the potential difference has a second, smaller exterior maximum at $r/r_H\simeq3.33$, $4.76$, $5.45$, and $7.82$, respectively, whose height decreases monotonically along the sequence.
For comparison, on the $b=6$ background with $y_H=1.70$ and on the inner polar background at $b=4.14$, the minima of $\mathcal{F}$ lie much closer to the corresponding light rings, as shown in Fig.~\ref{fig:profiles_reference}.
The quadrupole potential difference becomes negative near $r/r_H=1.69$ and $1.55$, respectively.
For the inner pair, this negative minimum nearly coincides with the light ring at $r/r_H=1.58$, while the region of negative squared polar angular propagation speed in Fig.~\ref{fig:polar_speed} lies still closer to the horizon.

\FloatBarrier

\FloatBarrier

The radial profiles in Figs.~\ref{fig:profiles}, \ref{fig:profiles_l3}, and \ref{fig:profiles_reference} illustrate how the scalar coupling modifies axial wave propagation on these backgrounds.
For the exponential coupling~\eqref{eq:fb_derivative}, whenever $y_H>1/\sqrt{2}$ the derivative coupling function $f_\phi(\phi)=\phi e^{-b\phi^2}$ attains its maximum outside the horizon at the radius $r_{\rm sh}$ defined by $\sqrt{b}\,\phi(r_{\rm sh})=1/\sqrt{2}$.
On the four hyperbolic $(0,1)$ EP backgrounds, $r_{\rm sh}$ lies outside the light ring ($r_{\rm LR}/r_H=1.45$, $1.48$, $1.48$, and $1.50$), at $r_{\rm sh}/r_H=3.06$ for axial $\ell=3$, $4.29$ for axial $\ell=2$, $4.87$ for polar $\ell=3$, and $7.02$ for polar $\ell=2$ (and at $r_{\rm sh}/r_H=9.89$ and $10.86$ for the two higher-overtone axial pairs).
Because $f_{\phi\phi}$ changes sign across $r_{\rm sh}$, the term $-4\lambda^2 B f''$ in Eq.~\eqref{eq:axialcoef} generates both the exterior minimum of $\mathcal{F}$ slightly inside $r_{\rm sh}$ and the outer secondary maximum of $\Delta V_{\rm ax}$ slightly outside $r_{\rm sh}$ shown in Figs.~\ref{fig:profiles} and \ref{fig:profiles_l3}.

Spontaneous scalarization  deforms the axial effective (Regge-Wheeler) potential outside the photon sphere, analogously to the localized deformations of the Schwarzschild potential by introducing the P\"oschl--Teller bump studied in Refs.~\cite{Cheung:2021bol,Cao:2025exceptionalline,OuldElHadj:2026vym,OuldElHadj:2026esa}.
This explains why two hyperbolic axial EPs exist in the $n=0$ branch of Fig.~\ref{fig:ep_locations}.
In the polar sector, spontaneous scalarization both modifies the diagonal metric potential relative to the Zerilli potential and couples the metric perturbation to scalar perturbation.  We wish to analyze both effects explicitly in Sec.~\ref{sec:polar_potentials}.
Comparing the two hyperbolic polar EPs also connects $r_{\rm sh}$ to the metric--scalar mixing. At the polar $\ell=2$ EP ($r_{\rm sh}/r_H=7.02$), the scalar weight is $6.9\%$ and the coalescence remains predominantly in the metric-led sector, while at the polar $\ell=3$ EP ($r_{\rm sh}/r_H=4.87$), the peak of $f_\phi$ lies closer to the horizon and the scalar weight rises to $31.8\%$ when the background remains hyperbolic.
In contrast, for the inner polar pair at $b=4.14$, the peak of $f_\phi$ lies at $r_{\rm sh}/r_H=1.85$ close to the light ring and the near-horizon coupling drives $c_{\rm pol,\Omega}^2<0$.

\subsection{Polar effective potentials and metric--scalar coupling mechanism}\label{sec:polar_potentials}

In the polar sector, scalarization changes the diagonal metric potential and couples the metric and scalar perturbations. To distinguish these effects, we first compare the potential shifts and then vary the off-diagonal terms at fixed background.
Using the same radial alignment as in Eq.~\eqref{eq:potential_shift}, we define the polar and axial potential shifts relative to the Schwarzschild solution by
\begin{equation}\label{eq:pol_shifts}
 \Delta V_{\rm Z}(r)=\widetilde V_{gg}(r)-V_{\rm Z}(r-r_H+2M),\qquad
 \Delta V_{\rm RW}(r)=\Delta V_{\rm ax}(r).
\end{equation}
For each background and multipole $\ell$, we define the maximum absolute difference outside the horizon as
\begin{equation}\label{eq:pol_shift_difference}
 \mathcal D_V=\max_{r>r_H} M^2\left|\Delta V_{\rm Z}(r)-\Delta V_{\rm RW}(r)\right|.
\end{equation}
Table~\ref{tab:pol_potentials} compares the four $(0,1)$ EP backgrounds with two solutions at the same polar EP couplings and smaller $y_H$, the $b=6$ reference, and the inner polar pair. On all eight backgrounds, $\mathcal Z$ in Eq.~\eqref{eq:pol_X_alg} remains strictly positive outside the horizon.

\begin{table}[!htbp]%
\centering
\caption{Characteristic radii in units of $r_H$, peak diagonal potentials and couplings, and potential shifts for the eight backgrounds. The speeds coincide at $r_{\rm cross}$, and $f_\phi$ is maximal at $r_{\rm sh}$. The last column gives $\mathcal D_V$ defined in Eq.~\eqref{eq:pol_shift_difference}.}\label{tab:pol_potentials}
\footnotesize
\renewcommand{\arraystretch}{1.15}
\setlength{\tabcolsep}{2.2pt}
\begin{tabular}{@{}lcccccccccc@{}}
\hline\hline
Background ($\ell$) & $b$ & $y_H$ & $\frac{r_{\rm LR}}{r_H}$ & $\frac{r_{\rm cross}}{r_H}$ & $\frac{r_{\rm sh}}{r_H}$ & $M^2\widetilde{V}_{gg}^{\max}$ & $M^2\widetilde{V}_{SS}^{\max}$ & $M^2\max\sqrt{|V_{gS}V_{Sg}|}$ & $M^2\Delta V_{\rm RW}^{\min}$ & $\mathcal D_V$ \\
\hline
Polar EP ($2$) & $188.23$ & $2.788$ & $1.50$ & $4.24$ & $7.02$ & $0.1771$ & $0.5345$ & $0.0703$ & $-0.0057$ & $0.0107$ \\
Polar EP ($3$) & $67.97$ & $2.494$ & $1.48$ & $2.98$ & $4.87$ & $0.4738$ & $1.0035$ & $0.2945$ & $-0.0093$ & $0.0243$ \\
Axial EP ($2$) & $53.47$ & $2.383$ & $1.48$ & $2.65$ & $4.29$ & $0.1915$ & $0.6620$ & $0.1442$ & $-0.0094$ & $0.0281$ \\
Axial EP ($3$) & $18.26$ & $2.078$ & $1.45$ & $1.92$ & $3.06$ & $0.5127$ & $1.6458$ & $0.6079$ & $+0.0000$ & $0.0739$ \\
\hline
Ref.\ $y_H=2.30$ ($2$) & $188.23$ & $2.300$ & $1.49$ & $2.52$ & $3.99$ & $0.1597$ & $0.4566$ & $0.0586$ & $-0.0014$ & $0.0061$ \\
Ref.\ $y_H=2.00$ ($3$) & $67.97$ & $2.000$ & $1.49$ & $1.89$ & $2.91$ & $0.4021$ & $0.7533$ & $0.2040$ & $+0.0000$ & $0.0119$ \\
Ref.\ $b=6$ ($2$) & $6.00$ & $1.700$ & $1.47$ & $1.33$ & $2.05$ & $0.2945$ & $1.6498$ & $0.4169$ & $-0.0569$ & $0.1998$ \\
Inner polar ($2$) & $4.14$ & $1.627$ & $1.58$ & $1.22$ & $1.85$ & $0.3888$ & $3.3449$ & $0.5636$ & $-0.1507$ & $0.3940$ \\
\hline\hline
\end{tabular}
\end{table}

\begin{figure}[!htbp]%
\centering
\subfigure[\enspace polar $\ell=2$ EP]{\includegraphics[width=.485\textwidth]{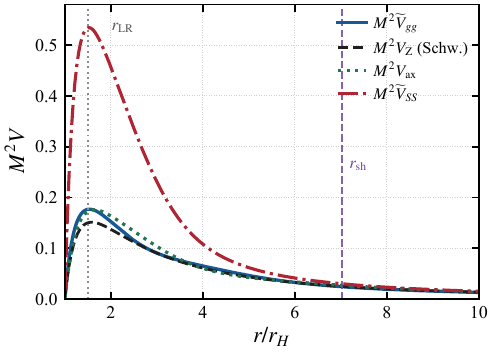}\label{fig:pol_pot_full:l2}}%
\hfill
\subfigure[\enspace polar $\ell=3$ EP]{\includegraphics[width=.485\textwidth]{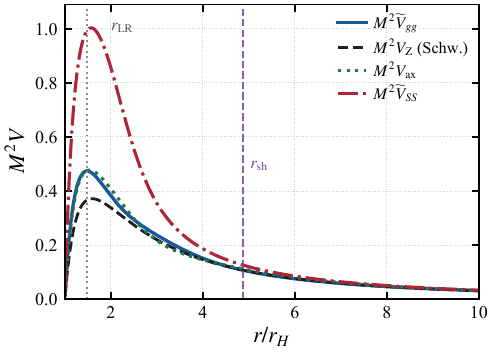}\label{fig:pol_pot_full:l3}}%
\caption{Diagonal polar effective potentials in characteristic coordinates at the (a) polar $\ell=2$ EP with $(b,y_H)=(188.23,2.788)$ and (b) polar $\ell=3$ EP with $(b,y_H)=(67.97,2.494)$. Blue solid, black dashed, green dotted, and red dash-dotted curves show $M^2\widetilde{V}_{gg}$, $M^2 V_{\rm Z}(r-r_H+2M)$, $M^2 V_{\rm ax}$, and $M^2\widetilde{V}_{SS}$, respectively.  Vertical gray dotted and purple dashed lines mark $r_{\rm LR}$ and $r_{\rm sh}$.}\label{fig:pol_pot_full}
\end{figure}

From Fig.~\ref{fig:pol_pot_full}, each diagonal potential displays a single barrier near the light ring (LR).
At both polar EPs, the peak of $M^2\widetilde V_{gg}$ lies noticeably above the  Zerilli barrier, while remaining close to the axial peak (Table~\ref{tab:pol_potentials}).
The scalar barrier is about three times as high as the metric barrier for $\ell=2$ and twice as high for $\ell=3$.
In the region $r_H<r<r_{\rm sh}$, $f_{\phi\phi}<0$ contributes to the higher scalar barrier through the effective mass term of  $-\lambda^2 f_{\phi\phi}\mathcal G/4$.

\begin{figure}[!htbp]%
\centering
\subfigure[\enspace speeds $c_r^2$]{\includegraphics[width=.325\textwidth]{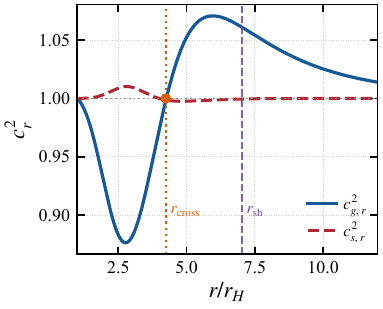}\label{fig:pol_pot_l2:speed}}%
\hfill
\subfigure[\enspace shifts $M^2\Delta V$]{\includegraphics[width=.325\textwidth]{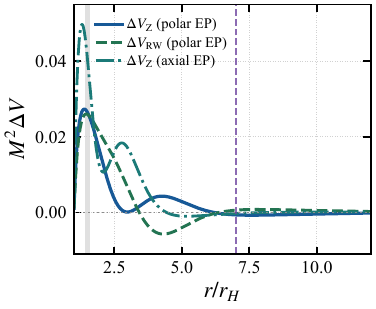}\label{fig:pol_pot_l2:full}}%
\hfill
\subfigure[\enspace outer region]{\includegraphics[width=.325\textwidth]{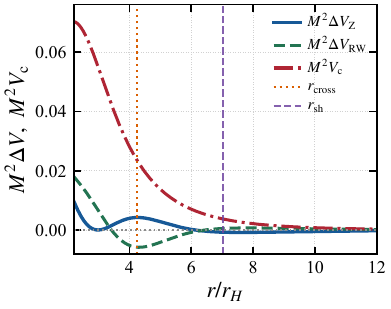}\label{fig:pol_pot_l2:outer}}%
\caption{Radial profiles at the polar $\ell=2$ EP, $(b,y_H)=(188.23,2.788)$. Panel (a) shows the squared radial  speeds. The orange and purple markers indicate $r_{\rm cross}$ and $r_{\rm sh}$, respectively. Panel (b) compares the two shifts of Eq.~\eqref{eq:pol_shifts} and includes $\Delta V_{\rm Z}$ on the axial EP background ($b=53.47$). Panel (c) enlarges the outer region and shows $M^2 V_{\rm c}$ (red dash-dotted curve) with $V_{\rm c}=\sqrt{|V_{gS}V_{Sg}|}$.}\label{fig:pol_pot_l2}
\end{figure}

\begin{figure}[!htbp]%
\centering
\subfigure[\enspace speeds $c_r^2$]{\includegraphics[width=.325\textwidth]{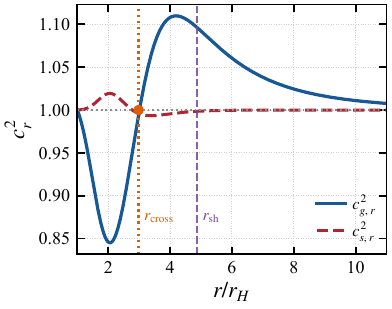}\label{fig:pol_pot_l3:speed}}%
\hfill
\subfigure[\enspace shifts $M^2\Delta V$]{\includegraphics[width=.325\textwidth]{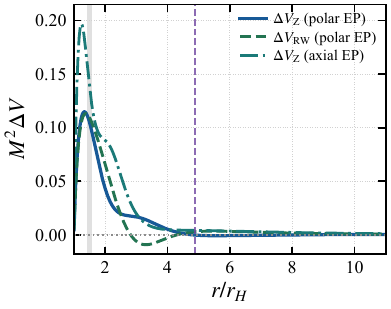}\label{fig:pol_pot_l3:full}}%
\hfill
\subfigure[\enspace outer region]{\includegraphics[width=.325\textwidth]{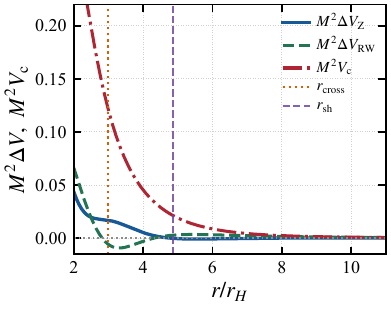}\label{fig:pol_pot_l3:outer}}%
\caption{Squared radial speeds, potential shifts and coupling as in Fig.~\ref{fig:pol_pot_l2} for the polar $\ell=3$ EP, $(b,y_H)=(67.97,2.494)$. The axial EP in (b) has $b=18.26$.}\label{fig:pol_pot_l3}
\end{figure}

Figures~\ref{fig:pol_pot_l2} and~\ref{fig:pol_pot_l3} show how the radial speeds and the two potential shifts vary across the exterior.
In Figs.~\ref{fig:pol_pot_l2:speed} and~\ref{fig:pol_pot_l3:speed}, the gravitational and scalar speeds cross at $r_{\rm cross}/r_H=4.24$ for $\ell=2$ and $2.98$ for $\ell=3$, between the light ring and $r_{\rm sh}$.
In Figs.~\ref{fig:pol_pot_l2:full} and~\ref{fig:pol_pot_l3:full}, both potential shifts have a positive peak near the light ring. Farther out, $\Delta V_{\rm RW}$ becomes negative near $r_{\rm cross}$ while $\Delta V_{\rm Z}$ remains positive.
The enlarged profiles in Figs.~\ref{fig:pol_pot_l2:outer} and~\ref{fig:pol_pot_l3:outer} show a reversal of these signs beyond $r_{\rm sh}$. The outer maxima of $M^2\Delta V_{\rm RW}$ are $0.00081$ and $0.00349$ for $\ell=2$ and $3$, respectively, while the corresponding minima of $M^2\Delta V_{\rm Z}$ are $-0.00073$ and $-0.00086$.

\begin{figure}[!htbp]%
\centering
\subfigure[\enspace potential shifts $M^2\Delta V$]{\includegraphics[width=.485\textwidth]{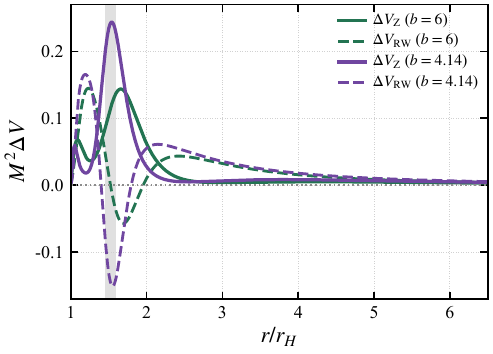}\label{fig:pol_pot_smallb:dV}}%
\hfill
\subfigure[\enspace couplings $M^2 V_{\rm c},\, M P_{\rm c}$]{\includegraphics[width=.485\textwidth]{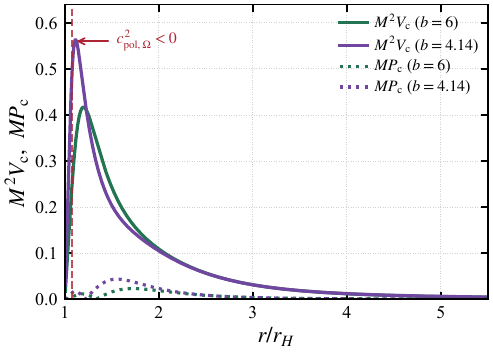}\label{fig:pol_pot_smallb:coup}}%
\caption{Small-$b$ quadrupole ($\ell=2$) potential shifts and coupling amplitudes for the hyperbolic reference $(b,y_H)=(6,1.70)$ (green) and the non-hyperbolic inner polar background $(4.14,1.627)$ (purple). Panel (a) compares $M^2\Delta V_{\rm Z}$ (solid) with $M^2\Delta V_{\rm RW}$ (dashed); panel (b) shows $M^2 V_{\rm c}$ (solid) and $M P_{\rm c}$ (dotted), with $V_{\rm c}=\sqrt{|V_{gS}V_{Sg}|}$ and $P_{\rm c}=\sqrt{|P_{gS}P_{Sg}|}$. The red dashed vertical line marks $r/r_H=1.08$ where $c_{\rm pol,\Omega}^2$ reaches its negative minimum at $b=4.14$.}\label{fig:pol_pot_smallb}
\end{figure}

For the off-diagonal terms, the potential coupling of $M^2 V_{\rm c}=M^2\sqrt{|V_{gS}V_{Sg}|}$ peaks between the light ring (RL) and $r_{\rm sh}$ for both polar EPs.
Its maximum is about four times larger for $\ell=3$ than for $\ell=2$, consistent with the larger scalar weight in the five-variable calculation.
Along the two fixed-$b$ cases, both $r_{\rm cross}$ and $r_{\rm sh}$ move outward as $y_H$ increases, and the potential peaks vary smoothly through $y_{\rm EP}$.
In contrast, for smaller $b$, the two shifts already have opposite signs near the light ring [Fig.~\ref{fig:pol_pot_smallb:dV}].
On the inner polar background ($b=4.14$), $M^2\Delta V_{\rm Z}$ rises to $0.244$ near the light ring while $M^2\Delta V_{\rm RW}$ dips to $-0.151$ [cf.\ Fig.~\ref{fig:profiles_reference:shift}], making $\mathcal D_V$ more than an order of magnitude larger than at the polar quadrupole EP (Table~\ref{tab:pol_potentials}).
In Fig.~\ref{fig:pol_pot_smallb:coup}, the potential coupling peaks near $1.11r_H$, close to the negative minimum of $c_{\rm pol,\Omega}^2$ in Fig.~\ref{fig:polar_speed}, whereas the derivative coupling peaks farther out near the light ring.

\begin{figure}[!htbp]%
\centering
\subfigure[\enspace polar $\ell=2$ EP]{\includegraphics[width=.485\textwidth]{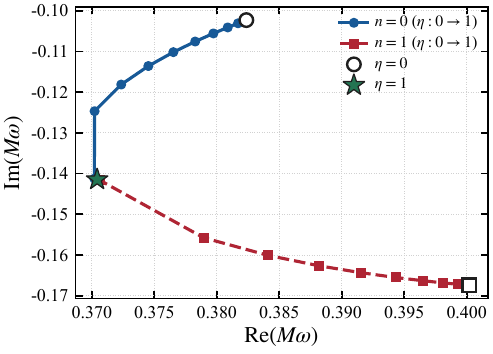}\label{fig:pol_homotopy:l2}}%
\hfill
\subfigure[\enspace polar $\ell=3$ EP]{\includegraphics[width=.485\textwidth]{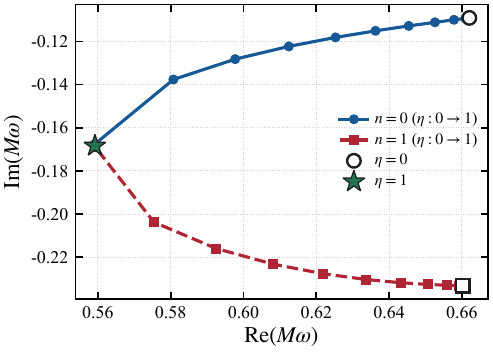}\label{fig:pol_homotopy:l3}}%
\caption{Metric-led polar frequencies as the coupling in Eq.~\eqref{eq:pol_homotopy} increases from $\eta=0$ (open symbols) to $1$ (star at the mean frequency). Panels (a) and (b) show the fundamental mode (blue circles) and first overtone (red squares) for $\ell=2$ and $3$, respectively.}\label{fig:pol_homotopy}
\end{figure}

\begin{figure}[!htbp]%
\centering
\includegraphics[width=.52\textwidth]{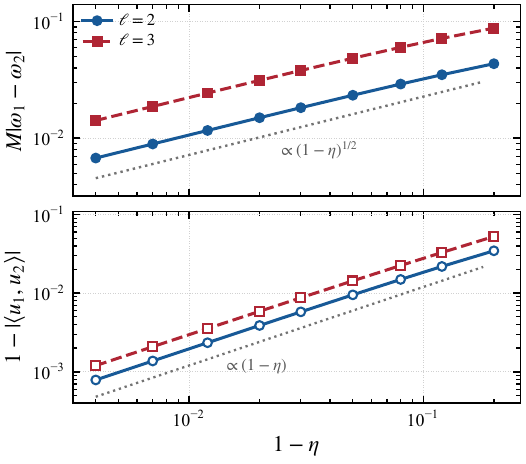}%
\caption{Frequency separation $M|\omega_1-\omega_2|$ (upper panel) and eigenvector overlap deviation $1-|\langle u_1,u_2\rangle|$ (lower panel) as functions of $1-\eta$ as $\eta$ varies in Eq.~\eqref{eq:pol_homotopy}. Blue circles and red squares denote $\ell=2$ and $3$, respectively, and the dotted lines indicate the reference slopes $1/2$ and $1$ in Eq.~\eqref{eq:coupling_scaling}.}\label{fig:pol_homotopy:puiseux}
\end{figure}

To isolate the effect of metric--scalar coupling on the two polar EPs, we keep the background and the diagonal operators fixed and vary the coupling strength $\eta$ from zero to unity according to
\begin{equation}\label{eq:pol_homotopy}
 \left(P_{gS},\,P_{Sg},\,V_{gS},\,V_{Sg}\right)\;\longrightarrow\;\eta\left(P_{gS},\,P_{Sg},\,V_{gS},\,V_{Sg}\right).
\end{equation}
At $\eta=0$ the two fields decouple, while $\eta=1$ gives the original polar equations.
Figure~\ref{fig:pol_homotopy} and Table~\ref{tab:pol_homotopy} show that the metric-led fundamental mode and its first overtone remain separated at $\eta=0$ on both backgrounds.
As the coupling increases, the damping rate of the fundamental mode increases and that of the overtone decreases, reducing the frequency separations monotonically to $0.00060$ and $0.00133$ at $N=48$ for $\ell=2$ and $3$, respectively.
In the $(G,S)$ variables, the basis-dependent scalar fraction $\|S\|^2/(\|G\|^2+\|S\|^2)$ reaches about $0.23$ for $\ell=2$ and $0.81$ for $\ell=3$ at full coupling.
To characterize the coalescence as $\eta\to1$, we fit the frequency separation and the overlap of the normalized collocation eigenvectors $u_1$ and $u_2$ in Fig.~\ref{fig:pol_homotopy:puiseux} to
\begin{equation}\label{eq:coupling_scaling}
 M|\omega_1-\omega_2|\propto(1-\eta)^{\alpha_\omega},\qquad
 1-|\langle u_1,u_2\rangle|\propto(1-\eta)^{\alpha_u}.
\end{equation}
The fitted exponents are close to $1/2$ and $1$, respectively. Therefore, on both backgrounds the off-diagonal coupling closes the frequency separation left by the deformed metric potential, exhibiting the square-root scaling characteristic of a second-order EP.

\begin{table}[!htbp]%
\centering
\caption{Polar frequencies for decoupled ($\eta=0$) and fully coupled ($\eta=1$) master fields at $N=48$. Here $\Delta_\omega=M|\omega_1-\omega_2|$ denotes the frequency separation and $\mathcal S$ is the dimensionless mean frequency. The exponents in Eq.~\eqref{eq:coupling_scaling} are fitted over $0.004\le1-\eta\le0.08$.}\label{tab:pol_homotopy}
\footnotesize
\renewcommand{\arraystretch}{1.15}
\setlength{\tabcolsep}{3.0pt}
\begin{tabular}{@{}lcccccc@{}}
\hline\hline
EP & $M\omega_{0,1}(\eta=0)$ & $\Delta_\omega(\eta=0)$ & $\mathcal S(\eta=1)$ & $\Delta_\omega(\eta=1)$ & $\alpha_\omega$ & $\alpha_u$ \\
\hline
Polar $\ell=2$ & $0.38237-0.10230\ii,\;0.40021-0.16746\ii$ & $0.06755$ & $0.37042-0.14145\ii$ & $0.00060$ & $0.4880$ & $0.9847$ \\
Polar $\ell=3$ & $0.66205-0.10914\ii,\;0.66022-0.23321\ii$ & $0.12409$ & $0.55919-0.16843\ii$ & $0.00133$ & $0.4827$ & $0.9808$ \\
\hline\hline
\end{tabular}
\end{table}%

\FloatBarrier

\subsection{Mode exchange and splitting near the exceptional points}\label{sec:topology_rd}

We track the modes around each of the four $(0,1)$ EPs by varying the background parameters along a counterclockwise ellipse,
\begin{equation}\label{eq:loop}
 \log_{10}b=\log_{10}b_c+a_b\cos\theta,\qquad
 y_H=y_c+a_y\sin\theta,\qquad 0\le\theta\le2\pi ,
\end{equation}
where $(\log_{10}b_c,y_c)$ is the center and $a_b$ and $a_y$ are the semiaxes.
We choose $(a_b,a_y)=(0.024,0.009)$ for the two axial EPs and $(0.024,0.012)$ for the two polar EPs.
For each EP, the first ellipse is centered at the EP and the second is displaced by $+0.064$ in $\log_{10}b$, evaluated at $32$ points per axial loop and $24$ per polar loop.

\begin{figure}[H]
\centering
\subfigure[\enspace axial $\ell=3$]{\includegraphics[width=.4\textwidth]{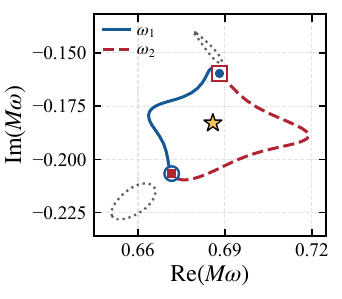}\label{fig:loops:ax3}}%
\hfill
\subfigure[\enspace axial $\ell=2$]{\includegraphics[width=.4\textwidth]{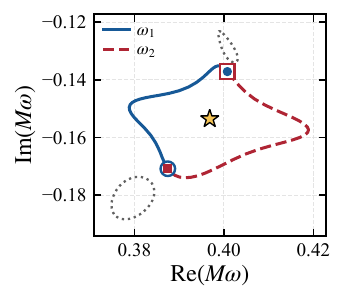}\label{fig:loops:ax2}}%
\\[2pt]
\subfigure[\enspace polar $\ell=3$]{\includegraphics[width=.4\textwidth]{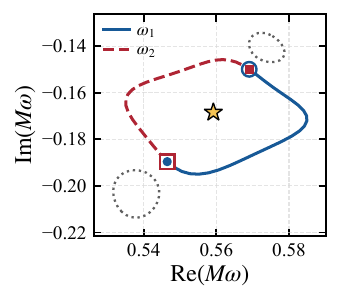}\label{fig:loops:pol3}}%
\hfill
\subfigure[\enspace polar $\ell=2$]{\includegraphics[width=.4\textwidth]{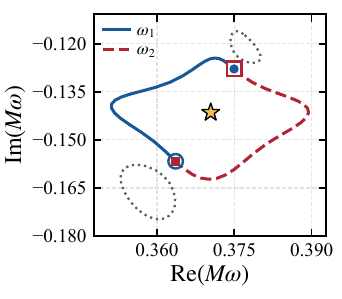}\label{fig:loops:pol2}}%
\caption{Complex frequency trajectories along the ellipses of Eq.~\eqref{eq:loop} near the four $(0,1)$ EPs. The blue solid and red dashed curves follow the two modes around the EP (star). Large open symbols at $\theta=0$ and small filled symbols at $2\pi$ show the exchange of the two frequencies. Gray dotted curves correspond to the displacement $\Delta\log_{10}b=0.064$.}\label{fig:loops}
\end{figure}

Since $M(\omega_1-\omega_2)=\pm\sqrt D$, an odd winding number $W_D=\Delta\arg D/(2\pi)$ interchanges the two roots.
In Fig.~\ref{fig:loops}, the two modes exchange frequencies after one loop around each of the four EPs, giving $W_D=-1$, whereas along the displaced loops each mode returns to its initial frequency with $W_D=0$.
For the higher-overtone axial $\ell=2$ pair at $b=226.7360$, evaluating $24$ points on ellipses with $(a_b,a_y)=(0.012,0.008)$ and displacing the comparison loop by $+0.035$ in $\log_{10}b$ similarly exchanges the modes on the enclosing loop ($W_D=-1$, minimum frequency separation $0.0146$) and leaves them unexchanged on the displaced loop ($W_D=0$, minimum frequency separation $0.0213$).

\begin{figure}[!htb]
\centering
\subfigure[\enspace axial $\ell=3$]{\includegraphics[width=.4\textwidth]{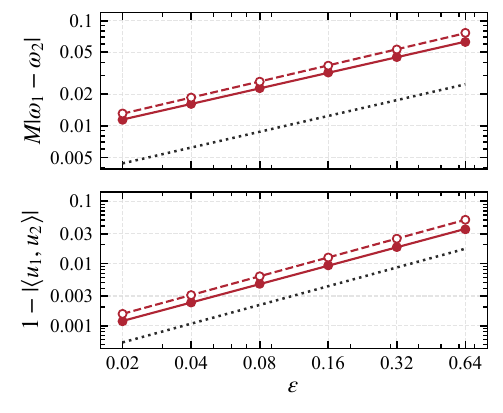}\label{fig:puiseux:ax3}}%
\hfill
\subfigure[\enspace axial $\ell=2$]{\includegraphics[width=.4\textwidth]{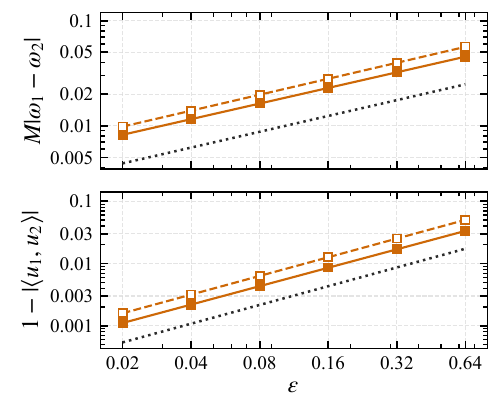}\label{fig:puiseux:ax2}}%
\\[4pt]
\subfigure[\enspace polar $\ell=3$]{\includegraphics[width=.4\textwidth]{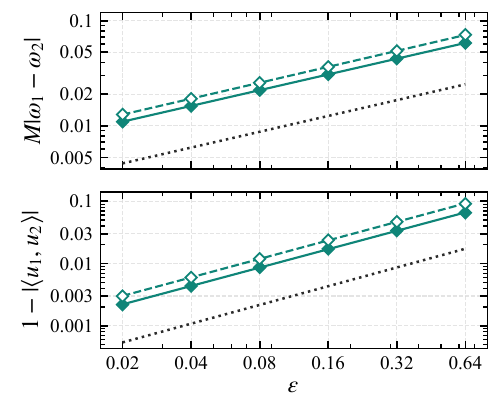}\label{fig:puiseux:pol3}}%
\hfill
\subfigure[\enspace polar $\ell=2$]{\includegraphics[width=.4\textwidth]{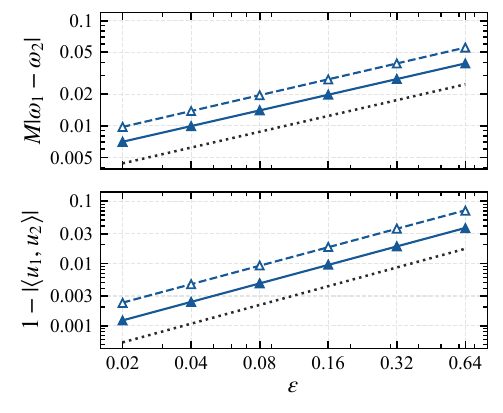}\label{fig:puiseux:pol2}}%
\caption{Frequency separation $M|\omega_1-\omega_2|$ (upper axes) and eigenvector overlap deviation $1-|\langle u_1,u_2\rangle|$ (lower axes) along the straight paths of Eq.~\eqref{eq:puiseux_ray}. Filled symbols with solid fits correspond to $\varphi=0.4$ radians, and open symbols with dashed fits to $\varphi=2.0$ radians. The dotted lines show the reference scaling exponents $1/2$ for $M|\omega_1-\omega_2|$ and $1$ for $1-|\langle u_1,u_2\rangle|$.}\label{fig:puiseux}
\end{figure}

To verify the second-order Puiseux scaling, we approach each of the four $(0,1)$ EPs along straight paths in the parameter plane
\begin{equation}\label{eq:puiseux_ray}
 \big(\log_{10}(b/b_{\rm EP}),y_H-y_{\rm EP}\big)
   =\varepsilon\left(0.08\cos\varphi,\sigma_y\sin\varphi\right),
\end{equation}
where $\varepsilon>0$ is the dimensionless displacement parameter, $\varphi$ is the direction angle, and $\sigma_y=0.03$ in the axial sector and $0.04$ in the polar sector.
Equation~\eqref{eq:ep_jacobian} implies that the leading variation of $D$ is linear in $\varepsilon$, so that $M|\omega_1-\omega_2|$ scales as $\varepsilon^{1/2}$.
For a second-order EP, the normalized eigenvectors $u_1$ and $u_2$ also coalesce with a leading correction of order $\varepsilon^{1/2}$~\cite{Heiss:2012qla}.
After aligning their phases, the squared norm $\|u_1-u_2\|^2$ equals $2(1-|\langle u_1,u_2\rangle|)$, where the inner product is the Hermitian product on the collocation grid.  The deviation of the eigenvector overlap from unity [$1-|\langle u_1,u_2\rangle|$]  scales linearly with $\varepsilon$.
Across all four $(0,1)$ EPs, power-law fits along both directions yield scaling exponents of $0.493$--$0.509$ for the frequency separation and $0.982$--$1.004$ for $1-|\langle u_1,u_2\rangle|$, as shown in Fig.~\ref{fig:puiseux} and Table~\ref{tab:puiseux}.

\begin{table}[!htb]
\centering
\caption{Winding numbers $W_{D,\rm enc}$ and $W_{D,\rm disp}$ for the enclosing and displaced loops, respectively, and scaling exponents fitted to $M|\omega_1-\omega_2|$ and $1-|\langle u_1,u_2\rangle|$ at six values $\varepsilon=0.02\times2^j$, $j=0,\ldots,5$. Angles are in radians.}\label{tab:puiseux}
\small
\renewcommand{\arraystretch}{1.1}
\begin{tabular}{ccccccc}
\hline\hline
 & & & \multicolumn{2}{c}{$M|\omega_1-\omega_2|$} & \multicolumn{2}{c}{$1-|\langle u_1,u_2\rangle|$}\\
\cline{4-5}\cline{6-7}
EP & $W_{D,\rm enc}$ & $W_{D,\rm disp}$ & $\varphi=0.4$ & $\varphi=2.0$ & $\varphi=0.4$ & $\varphi=2.0$ \\
\hline
Axial ($\ell=3$) & $-1$ & $0$ & $0.4925$ & $0.5090$ & $0.9829$ & $1.0041$ \\
Axial ($\ell=2$) & $-1$ & $0$ & $0.4937$ & $0.5047$ & $0.9833$ & $0.9969$ \\
Polar ($\ell=3$) & $-1$ & $0$ & $0.4976$ & $0.5033$ & $0.9816$ & $0.9880$ \\
Polar ($\ell=2$) & $-1$ & $0$ & $0.4953$ & $0.5016$ & $0.9871$ & $0.9862$ \\
\hline\hline
\end{tabular}
\end{table}
\FloatBarrier

\subsection{Time-domain axial ringdown}\label{sec:ringdown}
\begin{figure}[!htbp]
\centering
\subfigure[\enspace axial $\ell=3$]{\includegraphics[width=.45\textwidth]{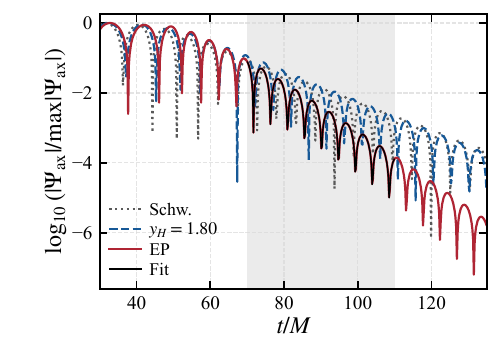}\label{fig:ringdown:ax3}}%
\hfill
\subfigure[\enspace axial $\ell=2$]{\includegraphics[width=.45\textwidth]{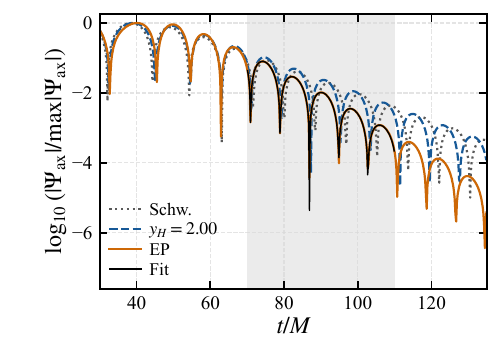}\label{fig:ringdown:ax2}}%
\caption{Normalized axial waveforms at $\rho_{\rm ax}=30M$. The solid red and orange curves show the axial $\ell=3$ and $\ell=2$ EPs, respectively. Blue dashed curves give the solutions at the same $b$ with $y_H=1.80$ and $2.00$, respectively. Gray dotted curves denote the Schwarzschild black hole. The black curves show the double-pole fits with unconstrained $\omega$ over the shaded interval $70\le t/M\le110$.}\label{fig:ringdown}
\end{figure}

Next, we describe the time-domain evolution for the axial sector. 
For the axial $\ell=3$ and $\ell=2$ EPs, we evolve Eq.~\eqref{eq:axwave} from a Gaussian pulse centered at $\rho_{\rm ax}=10M$ with width $2M$ and vanishing initial time derivative  when using a second-order leapfrog scheme with spatial step $\Delta\rho_{\rm ax}=0.04M$ and time step $0.02M$. Fixing the additive constant in Eq.~\eqref{eq:axtortoise} by $\rho_{\rm ax}(3M)=0$, we extract the waveform at $\rho_{\rm ax}=30M$.
For comparison, we evolve the same initial pulse on the Schwarzschild background and on scalarized black holes at the same couplings with $y_H=1.80$ for $\ell=3$ and $2.00$ for $\ell=2$.
We fit the resulting waveforms in Fig.~\ref{fig:ringdown} over $t_1=70M\le t\le t_2=110M$ using
\begin{equation}\label{eq:fit}
 \Psi_{\rm ax}(t)=\mathrm{Re}\!\left[
 \left(C_0+C_1\frac{t-t_1}{M}\right)e^{-\ii\omega(t-t_1)}\right],
\end{equation}
where $C_0$ and $C_1$ are complex amplitudes and setting $C_1=0$ yields the single-pole fit (one damped sinusoid).
For each value of $\omega$, the amplitudes are determined by linear least squares while the real and imaginary parts of $\omega$ are varied to minimize the residual.
We also fit $C_0$ and $C_1$ at fixed $\omega=\omega_{\rm FD}$ to quantify the secular growth of the envelope.

\begin{figure}[!htbp]
\centering

\subfigure[\enspace axial $\ell=3$]{\includegraphics[width=.4\textwidth]{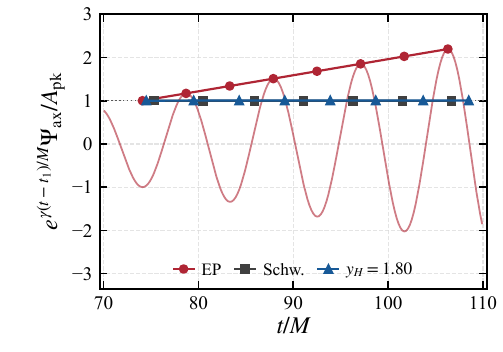}\label{fig:ringdown_peaks:ax3}}%
\hfill
\subfigure[\enspace axial $\ell=2$]{\includegraphics[width=.4\textwidth]{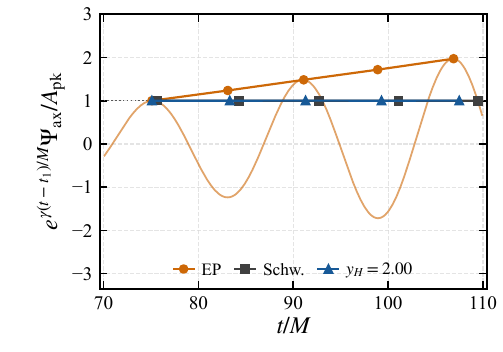}\label{fig:ringdown_peaks:ax2}}%
\caption{Axial waveforms with the exponential decay factored out. The thin curves show the EP waveforms. Circles, squares, and triangles mark successive peak amplitudes at the EPs, on the Schwarzschild background, and on the two scalarized comparison backgrounds of Fig.~\ref{fig:ringdown}, respectively. Each waveform is normalized by the amplitude $A_{\rm pk}$ of its first peak after $t_1=70M$, evaluated with the exponential decay removed.}\label{fig:ringdown_peaks}
\end{figure}

\FloatBarrier
To factor out the exponential decay in Eq.~\eqref{eq:fit}, we rescale each waveform by $\exp[\gamma(t-t_1)/M]$, where $\gamma=-M\,\mathrm{Im}\,\omega_{\rm FD}$ is the frequency-domain damping rate of that background.
Figure~\ref{fig:ringdown_peaks} shows that the rescaled peak amplitudes remain nearly constant on the Schwarzschild and comparison scalarized backgrounds, whereas they grow nearly linearly with time at both axial EPs.
For the fits at fixed $\omega_{\rm FD}$, the fitted envelope grows over $70\le t/M\le 110$ by a factor $|C_0+40C_1|/|C_0|=2.74$ for the axial $\ell=3$ EP and $2.42$ for the axial $\ell=2$ EP.

Table~\ref{tab:ringdown} compares the damping rates extracted from the waveforms with the frequency-domain values.
A single damped sinusoid yields $-M\,\mathrm{Im}\,\omega=0.14871$ for the axial $\ell=3$ EP and $0.12652$ for the axial $\ell=2$ EP, underestimating the frequency-domain damping rates by $18.7\%$ and $17.6\%$, respectively.
Including the linear-in-time term ($C_1\neq 0$) reduces the root-mean-square residual by factors of $80.2$ and $9.4$, and recovers the frequency-domain values to within $0.030\%$ and $0.457\%$.
At fixed $\omega=\omega_{\rm FD}$, the corresponding residual ratios are $571.5$ and $51.5$.
For the four comparison waveforms, single-pole fits recover the frequency-domain values to within $0.17\%$.
At the axial EPs, the residual frequency separation ($M|\omega_1-\omega_2|\simeq9\times10^{-4}$ at $N=48$) produces an accumulated phase difference below $0.04$ over the $40M$ fitting window, so the two damped exponentials are nearly collinear.
With normalized basis functions, a two-mode fit therefore has condition numbers $1059$ ($\ell=3$) and $1001$ ($\ell=2$), compared with $3.42$ and $4.08$ for the double-pole fit, and allowing both frequencies to vary yields spurious separations of $0.023$ and $0.068$, more than an order of magnitude above the frequency-domain separations.

\begin{table}[!htbp]
\centering
\caption{Axial ringdown fits at $\rho_{\rm ax}=30M$ over $70\le t/M\le110$. The subscripts $1{\rm p}$ and $2{\rm p}$ denote the single- and double-pole fits with unconstrained $\omega$. Parentheses give $100|\omega-\omega_{\rm FD}|/|\omega_{\rm FD}|$ in percent. The remaining columns give the ratio of the root-mean-square (RMS) residuals, the fitted envelope ratio over $t_2-t_1=40M$ at fixed $\omega_{\rm FD}$, and the condition number for the double-pole fit.}\label{tab:ringdown}
\footnotesize
\renewcommand{\arraystretch}{1.15}
\setlength{\tabcolsep}{2.0pt}
\begin{tabular}{ccccccc}
\hline\hline
Background ($\ell$) & $M\omega_{\rm FD}$ & $M\omega_{1\rm p}$ & $M\omega_{2\rm p}$ & $\frac{\mathrm{RMS}_{1\rm p}}{\mathrm{RMS}_{2\rm p}}$ & $\frac{|C_0+40C_1|}{|C_0|}$ & $\kappa_{2\rm p}$ \\
\hline
EP ($3$) & $0.68586-0.18297\ii$ & $0.67787-0.14871\ii$ ($4.96\%$) & $0.68603-0.18308\ii$ ($0.030\%$) & $80.2$ & $2.74$ & $3.42$ \\
$y_H=1.80$ ($3$) & $0.64958-0.09946\ii$ & $0.64869-0.09890\ii$ ($0.16\%$) & $0.65415-0.10839\ii$ ($1.53\%$) & $2.9$ & $1.02$ & $2.97$ \\
Schw.\ ($3$) & $0.59944-0.09270\ii$ & $0.59890-0.09295\ii$ ($0.10\%$) & $0.60579-0.09751\ii$ ($1.31\%$) & $2.5$ & $0.99$ & $2.96$ \\
\hline
EP ($2$) & $0.39683-0.15355\ii$ & $0.39272-0.12652\ii$ ($6.43\%$) & $0.39877-0.15373\ii$ ($0.457\%$) & $9.4$ & $2.42$ & $4.08$ \\
$y_H=2.00$ ($2$) & $0.38972-0.09249\ii$ & $0.38910-0.09234\ii$ ($0.16\%$) & $0.39466-0.09943\ii$ ($2.13\%$) & $2.1$ & $1.01$ & $3.35$ \\
Schw.\ ($2$) & $0.37367-0.08896\ii$ & $0.37304-0.08903\ii$ ($0.17\%$) & $0.37926-0.09527\ii$ ($2.19\%$) & $2.2$ & $1.00$ & $3.35$ \\
\hline\hline
\end{tabular}
\end{table}

\FloatBarrier

At fixed coupling $b\ne b_{\rm EP}$, the one-dimensional static branch passes through an avoided crossing of minimum frequency separation.
To quantify the damping-rate underestimation along fixed-$b$ branches, we displace $b$ by $\Delta b/b_{\rm EP}=\pm5\%$ and $\pm10\%$ for both axial multipoles, locate the rescaled horizon scalar field $y_H^*$ that minimizes $M|\omega_1-\omega_2|$ along each branch, and repeat the time evolution and fitting over $70\le t/M\le110$.

All eight avoided-crossing backgrounds satisfy Eq.~\eqref{eq:hyperbolicity}.
As is summarized in Table~\ref{tab:off_ep}, for minimum frequency separations $M|\omega_1-\omega_2|=0.030$--$0.062$, the single-pole fit underestimates the damping rate $-M\,\mathrm{Im}\,\omega_0$ of the least-damped mode by $10.8\%$--$12.0\%$ at $\Delta b/b_{\rm EP}=\pm5\%$ and by $8.0\%$--$9.2\%$ at $\pm10\%$ (and underestimates the mean damping rate $-\mathrm{Im}\,\mathcal {S}$ by $17.2\%$--$19.5\%$).
Across all eight branches, the double-pole fit reduces the root-mean-square residual by factors of $16.8$--$36.9$ for $\ell=3$ and $6.1$--$10.8$ for $\ell=2$, recovering the mean frequency $\mathcal{S}$  within $0.66\%$--$2.38\%$.
The damping-rate underestimation by a single-pole fit thus persists across avoided crossings over a finite range of $b$ around $b_{\rm EP}$.

\begin{table}[!htbp]
\centering
\caption{Axial ringdown fits for $b\ne b_{\rm EP}$ at the avoided crossing $y_H^*$ along fixed-$b$ scalarized branches displaced by $\Delta b/b_{\rm EP}=\pm5\%$ and $\pm10\%$, over $70\le t/M\le110$. Here $\omega_0$ is the least-damped mode of the pair, $\mathcal S$ is the mean frequency, and $\delta\gamma_0$ ($\delta\gamma_{\mathcal S}$) gives the percentage error of the single-pole damping rate $-M\,\mathrm{Im}\,\omega_{1\rm p}$ relative to $-M\,\mathrm{Im}\,\omega_0$ ($-\mathrm{Im}\,\mathcal {S})$.}\label{tab:off_ep}
\footnotesize
\renewcommand{\arraystretch}{1.15}
\setlength{\tabcolsep}{2.2pt}
\begin{tabular}{@{}ccccccccc@{}}
\hline\hline
$\ell$ & $\Delta b/b_{\rm EP}$ & $b$ & $y_H^*$ & $M|\omega_1-\omega_2|$ & $M\omega_0$ & $M\omega_{1\rm p}$ ($\delta\gamma_0$, $\delta\gamma_{\mathcal S}$) & $M\omega_{2\rm p}$ & $\frac{\mathrm{RMS}_{1\rm p}}{\mathrm{RMS}_{2\rm p}}$ \\
\hline
$3$ & $-10\%$ & $16.434$ & $2.0631$ & $0.0622$ & $0.6724-0.1638\ii$ & $0.6788-0.1488\ii$ ($-9.2\%$, $-19.0\%$) & $0.6816-0.1827\ii$ & $16.8$ \\
$3$ & $-5\%$  & $17.347$ & $2.0681$ & $0.0436$ & $0.6761-0.1671\ii$ & $0.6782-0.1477\ii$ ($-11.6\%$, $-19.5\%$) & $0.6838-0.1812\ii$ & $29.4$ \\
$3$ & $+5\%$  & $19.173$ & $2.0831$ & $0.0414$ & $0.6923-0.1654\ii$ & $0.6773-0.1475\ii$ ($-10.8\%$, $-19.3\%$) & $0.6878-0.1811\ii$ & $36.9$ \\
$3$ & $+10\%$ & $20.086$ & $2.0931$ & $0.0566$ & $0.6960-0.1613\ii$ & $0.6773-0.1484\ii$ ($-8.0\%$, $-18.6\%$) & $0.6903-0.1826\ii$ & $22.8$ \\
\hline
$2$ & $-10\%$ & $48.122$ & $2.3675$ & $0.0444$ & $0.3866-0.1388\ii$ & $0.3926-0.1266\ii$ ($-8.8\%$, $-18.1\%$) & $0.3953-0.1532\ii$ & $6.1$ \\
$2$ & $-5\%$  & $50.795$ & $2.3775$ & $0.0311$ & $0.3869-0.1445\ii$ & $0.3925-0.1272\ii$ ($-12.0\%$, $-17.2\%$) & $0.3969-0.1548\ii$ & $8.0$ \\
$2$ & $+5\%$  & $56.142$ & $2.3875$ & $0.0297$ & $0.4033-0.1415\ii$ & $0.3929-0.1258\ii$ ($-11.1\%$, $-18.0\%$) & $0.4005-0.1527\ii$ & $10.4$ \\
$2$ & $+10\%$ & $58.815$ & $2.3925$ & $0.0411$ & $0.4047-0.1369\ii$ & $0.3930-0.1252\ii$ ($-8.6\%$, $-18.3\%$) & $0.4020-0.1516\ii$ & $10.8$ \\
\hline\hline
\end{tabular}
\end{table}

\FloatBarrier
\subsection{Coupled polar time-domain ringdown}\label{sec:polar_ringdown}

We evolve Eqs.~\eqref{eq:pol_master_G} and~\eqref{eq:pol_master_S} in the dimensionless coordinates $\tau=t/M$ and $x=r_*/M$ using fourth-order centered finite differences in space and fourth-order Runge--Kutta (RK4) integration in time, with background coefficients tabulated on $\xi\in[-10,8.5]$ ($\Delta\xi=0.004$), grid spacing $\Delta x=0.04$, and Courant factor $\Delta\tau/\Delta x=0.35$.
The computational domain $x\in[-(\tau_{\max}+20),\tau_{\max}+180]$ prevents boundary reflections from reaching the extraction radii $x_{\rm obs}=20,30,40$ during the evolution.
We impose the initial Gaussian pulse $\psi_0(x)=\exp[-(x-10)^2/8]$ in either the metric field $(G,S)=(\psi_0,0)$ or the scalar field $(G,S)=(0,\psi_0)$, with vanishing initial time derivatives. The label before the arrow specifies the initial pulse and the label after it denotes the extracted field.
In the Schwarzschild limit, a pure metric pulse recovers the $\ell=2$ and $\ell=3$ Zerilli-fundamental frequencies accuratel,y while $S$ remains identically zero. In addition, grid-refinement, domain-enlargement, and time-integrator checks on the polar $\ell=3$ EP background confirm numerical convergence (halving $\Delta x$ changes the waveforms by less than $10^{-6}$ in relative $L_\infty$ norm, and enlarging the spatial domain alters them by less than $10^{-11}$). Reconstructing $(H_0,H_1,H_2,K,\chi)$ from the evolved master fields at $t/M=40,60,80,100$ over $-5\le x\le35$ satisfies the $tr$, $ti$, trace-free angular, and linearized $tt$ Einstein constraints to normalized RMS residuals below $10^{-6}$.

\begin{figure}[!htbp]%

\centering
\subfigure[\enspace $\ell=2$, metric field $G$]{\includegraphics[width=.45\textwidth]{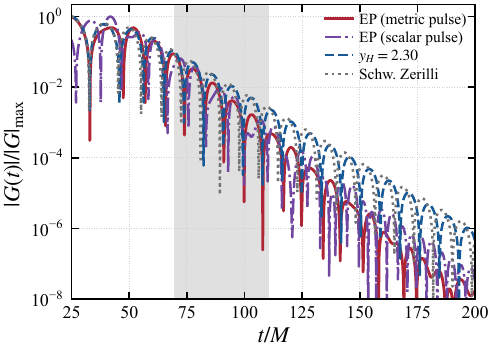}\label{fig:pol_waveforms:l2g}}%
\hfill
\subfigure[\enspace $\ell=2$, scalar field $S$]{\includegraphics[width=.45\textwidth]{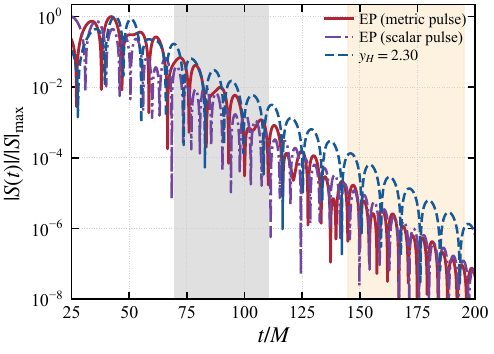}\label{fig:pol_waveforms:l2s}}%
\\[3pt]
\subfigure[\enspace $\ell=3$, metric field $G$]{\includegraphics[width=.45\textwidth]{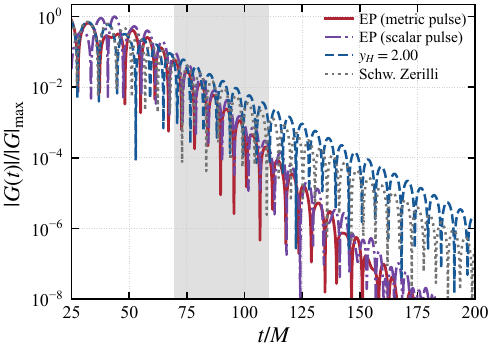}\label{fig:pol_waveforms:l3g}}%
\hfill
\subfigure[\enspace $\ell=3$, scalar field $S$]{\includegraphics[width=.45\textwidth]{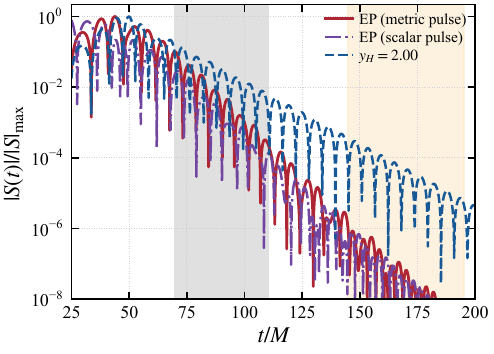}\label{fig:pol_waveforms:l3s}}%
\caption{Normalized polar waveforms at $x_{\rm obs}=30$ for $\ell=2$ in (a,b) and $\ell=3$ in (c,d). Red solid and purple dash-dotted curves correspond to metric and scalar initial pulses at the EPs, respectively. Blue dashed curves give the metric-pulse results at the same $b$ with $y_H=2.30$ for $\ell=2$ and $2.00$ for $\ell=3$. Gray dotted curves in (a,c) show the Schwarzschild response. Gray shading marks the primary fitting window $70\le t/M\le110$, and light-orange shading in (b,d) indicates  the late-time scalar-led regime $145\le t/M\le195$.}\label{fig:pol_waveforms}
\end{figure}

On the polar EP backgrounds, the coalescing metric-led pair is accompanied by a scalar-led fundamental mode $\omega_{\mathrm{sc},0}$ and a more rapidly damped low-frequency mode $\omega_{\rm low}$.
From the five-variable spectrum at $N=64$, the reference frequencies used for the time-domain comparisons are
\begin{align}
 \text{Polar }\ell=2\text{ EP:}\quad
 M\omega_{\rm EP}&=0.37042-0.14145\ii,\qquad M\omega_{\mathrm{sc},0}=0.73189-0.09991\ii, \nonumber\\
 M\omega_{\rm low}&=0.13920-0.15835\ii, \label{eq:pol_triplet_l2}\\[2pt]
 \text{Polar }\ell=3\text{ EP:}\quad
 M\omega_{\rm EP}&=0.55919-0.16840\ii,\qquad M\omega_{\mathrm{sc},0}=1.05760-0.11803\ii, \nonumber\\
 M\omega_{\rm low}&=0.34011-0.22995\ii. \label{eq:pol_triplet_l3}
\end{align}
In both cases the scalar-led mode has the smallest damping rate among these three modes, with an oscillation frequency about $1.9$--$2.0$ times the metric-led frequency.
Figure~\ref{fig:pol_waveforms} compares the waveforms at the two polar EPs with scalarized solutions at the same $b$ and smaller $y_H$.
For a metric initial pulse, the metric field decays more rapidly at each EP than on the comparison backgrounds over $70\le t/M\le110$.
At later times, highlighted by the shaded band $145\le t/M\le195$ in Figs.~\ref{fig:pol_waveforms:l2s} and~\ref{fig:pol_waveforms:l3s}, the scalar field retains a prominent higher-frequency oscillation from the slower-decaying scalar-led mode before the asymptotic power-law tail~\cite{Price:1971fb,Gundlach:1993tp} sets in.

\begin{figure}[!htbp]%

\centering
\subfigure[\enspace $\ell=2$, metric field $G$]{\includegraphics[width=.45\textwidth]{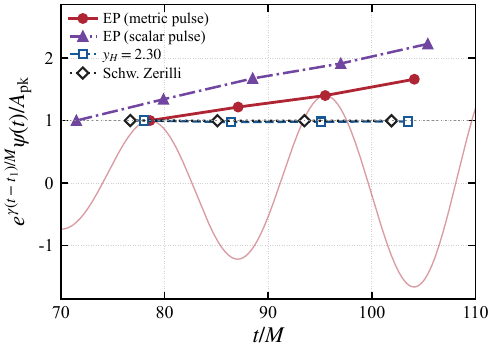}\label{fig:pol_growth:l2g}}%
\hfill
\subfigure[\enspace $\ell=2$, scalar field $S$]{\includegraphics[width=.45\textwidth]{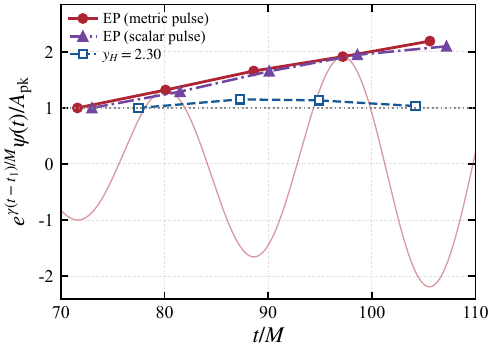}\label{fig:pol_growth:l2s}}%
\\[3pt]
\subfigure[\enspace $\ell=3$, metric field $G$]{\includegraphics[width=.45\textwidth]{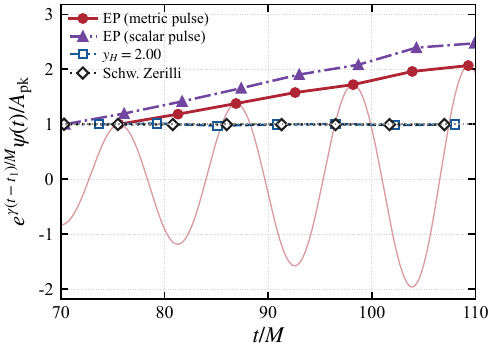}\label{fig:pol_growth:l3g}}%
\hfill
\subfigure[\enspace $\ell=3$, scalar field $S$]{\includegraphics[width=.45\textwidth]{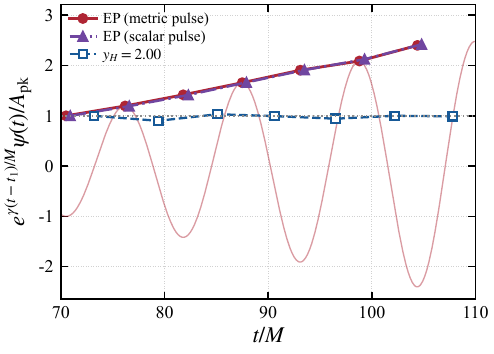}\label{fig:pol_growth:l3s}}%
\caption{Polar waveforms after factoring out the exponential decay, for $\ell=2$ in (a,b) and $\ell=3$ in (c,d), as in Fig.~\ref{fig:pol_waveforms}. The rescaling factor is $e^{\gamma T}$ with $\gamma=-M\,\mathrm{Im}\,\omega_{\rm FD}$, and $A_{\rm pk}$ denotes  the first rescaled peak amplitude in the fitting window. Thin red curves show the metric-pulse waveforms after subtraction of the scalar-led mode. Circles and triangles mark the EP peaks for metric and scalar pulses, respectively. Squares and diamonds denote the scalarized and Schwarzschild comparison backgrounds.}\label{fig:pol_growth}
\end{figure}

To separate the metric-led contribution from the two simple poles, we fit $\psi\in\{G,S\}$ over $70\le t/M\le110$ using
\begin{equation}\label{eq:pol_fit_templates}
 \psi(t)=\mathrm{Re}\!\left[(C_0+C_1T)e^{-\ii M\omega_g T}
 + C_s e^{-\ii M\omega_s T}+C_{\rm low} e^{-\ii M\omega_{\rm low}T}\right],
\end{equation}
where $T=(t-t_1)/M$ with $t_1=70M$, and $\omega_g$, $\omega_s$ correspond to $\omega_{\rm EP}$ and $\omega_{\mathrm{sc},0}$ in Eqs.~\eqref{eq:pol_triplet_l2} and~\eqref{eq:pol_triplet_l3}.
We denote the three-mode fits with $C_1=0$ and with $C_1$ free by $(1{\rm p},\,3)$ and $(2{\rm p},\,3)$, respectively. Omitting the low-frequency mode yields the two-mode fits $(1{\rm p}+{\rm sc})$ and $(2{\rm p}+{\rm sc})$.
In an unconstrained fit all included frequencies are varied, whereas in a fixed-frequency fit they are set to their frequency-domain values and only the complex amplitudes are fitted.
In Fig.~\ref{fig:pol_growth}, we subtract the scalar-led term obtained from the $(2{\rm p}+{\rm sc})$ fit and factor out the metric-led exponential decay as in Fig.~\ref{fig:ringdown_peaks}.
The rescaled peak amplitudes increase approximately linearly at the EPs in both $G$ and $S$, whereas the comparison waveforms exhibit nearly constant peak amplitudes.

Table~\ref{tab:pol_ringdown_ep} compares the fitted frequencies and residuals across both initial pulses and both extracted fields.
The $(1{\rm p}+{\rm sc})$ fit underestimates the EP damping rate by roughly $18\%$--$21\%$ for $\ell=2$ and $17\%$--$18\%$ for $\ell=3$; adding the low-frequency simple pole in $(1{\rm p},\,3)$ does not remove this bias, which remains substantial across all channels.
Allowing $C_1$ to vary in the $(2{\rm p},\,3)$ model reduces the RMS residual by one to two orders of magnitude and recovers $\omega_g$ accurately in seven of the eight cases, with an error near $1\%$ only for the $\ell=2$ scalar pulse measured in $S$, where the scalar-led amplitude already exceeds the metric-led amplitude at $t_1$.
The off-diagonal responses (the $S$ response to a metric pulse and the $G$ response to a scalar pulse) yield nearly identical damping-rate biases and envelope growth for each multipole.

\begin{table}[!htbp]%

\centering
\caption{Polar ringdown fits at $x_{\rm obs}=30$ over $70\le t/M\le110$. Parentheses give the signed damping-rate error for the $(1{\rm p}+{\rm sc})$ fit and the relative complex-frequency error for the $(2{\rm p},\,3)$ fit. The residual ratios $\mathcal{R}_{\rm free}$ and $\mathcal{R}_{\rm fix}$ denote $\mathrm{RMS}_{1{\rm p},\,3}/\mathrm{RMS}_{2{\rm p},\,3}$ for unconstrained and fixed frequencies, respectively. The last two columns give the rescaled envelope ratio $\mathcal{A}=|C_0+40C_1|/|C_0|$ and the amplitude ratio $|C_s/C_0|$ at fixed frequencies. The last four rows list single-pole fits against the frequency-domain fundamental mode $M\omega_0$, with $\mathcal{R}_{\rm fix}$ and $\mathcal{A}$ evaluated from Eq.~\eqref{eq:fit}.}\label{tab:pol_ringdown_ep}
\footnotesize
\renewcommand{\arraystretch}{1.14}
\setlength{\tabcolsep}{2.0pt}
\begin{tabular}{@{}lcccccc@{}}
\hline\hline
Background (pulse $\to$ field) & $M\omega_{1{\rm p}+{\rm sc}}$ ($\delta\gamma$) & $M\omega_{2{\rm p},\,3}$ (error) & $\mathcal{R}_{\rm free}$ & $\mathcal{R}_{\rm fix}$ & $\mathcal{A}$ & $|C_s/C_0|$ \\
\hline
$\ell=2$ EP (metric $\to G$) & $0.36323-0.11551\ii$ ($-18.3\%$) & $0.37027-0.14117\ii$ ($0.080\%$) & $248.8$ & $165.0$ & $2.35$ & $0.040$ \\
$\ell=2$ EP (metric $\to S$) & $0.36519-0.11246\ii$ ($-20.5\%$) & $0.37064-0.14106\ii$ ($0.114\%$) & $55.3$ & $244.4$ & $2.40$ & $0.256$ \\
$\ell=2$ EP (scalar $\to G$) & $0.36387-0.11229\ii$ ($-20.6\%$) & $0.37092-0.14115\ii$ ($0.147\%$) & $54.6$ & $220.2$ & $2.38$ & $0.281$ \\
$\ell=2$ EP (scalar $\to S$) & $0.36697-0.11167\ii$ ($-21.1\%$) & $0.36964-0.14542\ii$ ($1.020\%$) & $10.7$ & $36.5$ & $2.54$ & $1.834$ \\
\hline
$\ell=3$ EP (metric $\to G$) & $0.55578-0.13911\ii$ ($-17.4\%$) & $0.55931-0.16857\ii$ ($0.036\%$) & $38.2$ & $716.0$ & $2.55$ & $0.026$ \\
$\ell=3$ EP (metric $\to S$) & $0.55517-0.13876\ii$ ($-17.6\%$) & $0.55914-0.16852\ii$ ($0.022\%$) & $141.7$ & $822.9$ & $2.66$ & $0.072$ \\
$\ell=3$ EP (scalar $\to G$) & $0.55519-0.13890\ii$ ($-17.5\%$) & $0.55915-0.16852\ii$ ($0.022\%$) & $135.5$ & $859.9$ & $2.64$ & $0.065$ \\
$\ell=3$ EP (scalar $\to S$) & $0.55387-0.13864\ii$ ($-17.7\%$) & $0.55927-0.16856\ii$ ($0.031\%$) & $71.8$ & $692.3$ & $2.76$ & $0.180$ \\
\hline
Reference ($G$) & $M\omega_{1{\rm p}}$ ($\delta\gamma$) & $M\omega_0$ & --- & $\mathcal{R}_{\rm fix}$ & $\mathcal{A}$ & --- \\
\hline
Ref.\ $y_H=2.30$ ($\ell=2$, $G$) & $0.36904-0.08919\ii$ ($-1.4\%$) & $0.36857-0.09045\ii$ & --- & $1.15$ & $1.05$ & --- \\
Schw.\ Zerilli ($\ell=2$, $G$) & $0.37298-0.08896\ii$ ($-0.01\%$) & $0.37367-0.08896\ii$ & --- & $2.04$ & $1.00$ & --- \\
Ref.\ $y_H=2.00$ ($\ell=3$, $G$) & $0.54963-0.08066\ii$ ($-0.7\%$) & $0.54868-0.08121\ii$ & --- & $1.04$ & $1.02$ & --- \\
Schw.\ Zerilli ($\ell=3$, $G$) & $0.59887-0.09300\ii$ ($+0.3\%$) & $0.59944-0.09270\ii$ & --- & $2.05$ & $0.99$ & --- \\
\hline\hline
\end{tabular}
\end{table}

\begin{figure}[!htbp]%
\centering
\subfigure[\enspace polar $\ell=2$ EP]{\includegraphics[width=.485\textwidth]{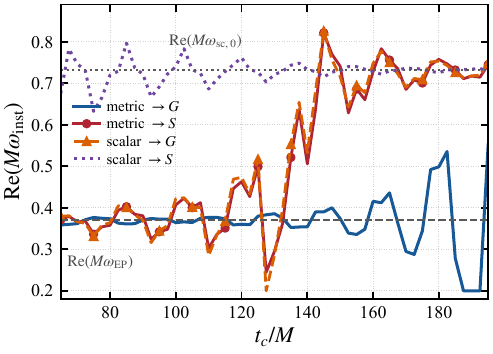}\label{fig:pol_takeover:l2}}%
\hfill
\subfigure[\enspace polar $\ell=3$ EP]{\includegraphics[width=.485\textwidth]{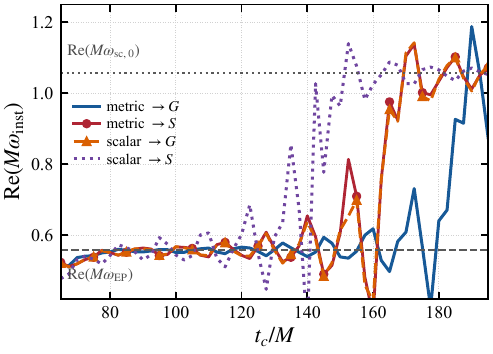}\label{fig:pol_takeover:l3}}%
\caption{Local single-mode frequencies $\mathrm{Re}(M\omega_{\rm inst})$ from single damped-sinusoid fits in moving windows of width $28M$ centered at $t_c$, for (a) $\ell=2$ and (b) $\ell=3$ at $x_{\rm obs}=30$. Horizontal dashed and dotted lines denote the metric-led and scalar-led frequencies, respectively. The two off-diagonal fits (red circles and orange triangles) approach the scalar-led frequency at late times. The fitting range is $0.20\le\mathrm{Re}(M\omega_{\rm inst})\le1.40$.}\label{fig:pol_takeover}
\end{figure}

Furthermore, varying the extraction radius over $x_{\rm obs}=20,30,40$ with correspondingly shifted windows leaves the $(1{\rm p},\,3)$ damping-rate bias virtually unchanged, and shifting the $40M$ window at $x_{\rm obs}=30$ by $\pm5M$ preserves both the systematic underestimate of the single-pole fit and the accurate recovery of $\omega_g$ by the $(2{\rm p},\,3)$ template.
The late-time evolution reflects the competition between initial excitation and the different damping rates. From Eq.~\eqref{eq:pol_fit_templates}, the ratio of the scalar-led and metric-led envelopes at the EP is
\begin{equation}\label{eq:polar_envelopes}
 \frac{A_{\rm sc}(T)}{A_g(T)}
 =\frac{|C_s|}{|C_0+C_1T|}\,e^{(\gamma_g-\gamma_s)T},
 \qquad \gamma_j=-M\,\mathrm{Im}\,\omega_j,\quad j=g,s.
\end{equation}
From the frequency-domain spectrum, $\gamma_g-\gamma_s$ is $0.0415$ for $\ell=2$ and $0.0504$ for $\ell=3$. The exponential factor favors the scalar-led mode at late times, while the linear growth of $|C_0+C_1T|$ delays the crossover when the metric-led mode initially dominates.
Accordingly, Fig.~\ref{fig:pol_takeover} tracks the local single-mode frequency $\omega_{\rm inst}$ obtained by fitting a single damped sinusoid in moving windows of width $28M$ centered at $t_c$.
The two off-diagonal curves follow each other closely and approach $\mathrm{Re}(M\omega_{\mathrm{sc},0})$ at late times.
For $\ell=2$, the scalar response to a scalar pulse is already close to this frequency in the first window, whereas the metric response to a metric pulse fluctuates near the lower edge of the search range at late times once the metric-led signal has decayed.
In the remaining responses, the upward frequency shift toward roughly twice the metric-led frequency reflects the slower decay of the scalar-led mode.

\begin{figure}[!htbp]%
\centering
\subfigure[\enspace polar $\ell=2$]{\includegraphics[width=.485\textwidth]{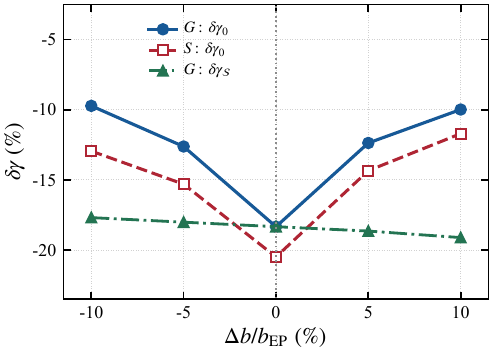}\label{fig:pol_avoided:l2}}%
\hfill
\subfigure[\enspace polar $\ell=3$]{\includegraphics[width=.485\textwidth]{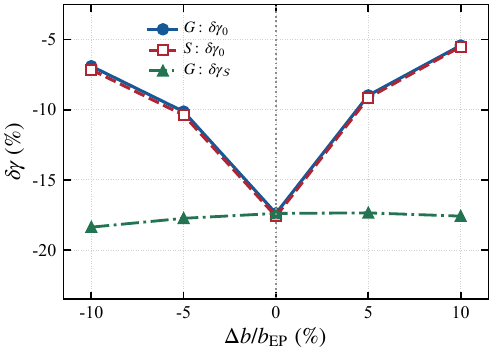}\label{fig:pol_avoided:l3}}%
\caption{Damping-rate bias of the $(1{\rm p}+{\rm sc})$ fit for a metric initial pulse at (a) $\ell=2$ and (b) $\ell=3$. Blue circles and red squares give $\delta\gamma_0$ in $G$ and $S$, respectively. Green triangles give $\delta\gamma_{\mathcal S}$ in $G$, where the subscript denotes the mean frequency $\mathcal S$ [Eq.~\eqref{eq:avoid_bias}]. The central points correspond to the EP fits in Table~\ref{tab:pol_ringdown_ep}.}\label{fig:pol_avoided}
\end{figure}

Finally, we repeat the avoided-crossing analysis of Sec.~\ref{sec:ringdown} for the two polar multipoles using a metric initial pulse.
For all eight displaced branches, the hyperbolicity conditions in Eq.~\eqref{eq:hyperbolicity} hold at $y_H^*$.
As in Table~\ref{tab:off_ep}, along each fixed-$b$ case we locate the avoided crossing and define the percentage damping-rate biases by
\begin{equation}\label{eq:avoid_bias}
 y_H^*(b)=\underset{y_H}{\mathrm{arg\,min}}\,M|\omega_1-\omega_2|,\qquad
 \delta\gamma_j=100\,\frac{\gamma_{\rm fit}-\gamma_j}{\gamma_j},\qquad j=0,\mathcal S,
\end{equation}
where $\gamma_0=-M\,\mathrm{Im}\,\omega_0$ is the damping rate of the less damped mode of the metric-led pair, $\gamma_{\mathcal S}=-\mathrm{Im}\,\mathcal S$ is the mean damping rate, and $\gamma_{\rm fit}$ is evaluated from the metric-led frequency of the $(1{\rm p}+{\rm sc})$ fit to each field.
From Fig.~\ref{fig:pol_avoided} and Table~\ref{tab:off_ep_polar}, the damping-rate bias relative to $\gamma_{\mathcal S}$ stays close to $-18\%$ across all displaced branches in the metric field, whereas the underestimate relative to $\gamma_0$ decreases in magnitude as $b$ moves away from $b_{\rm EP}$.
In addition, at the same fractional displacement, the polar quadrupole frequency separations are smaller than the axial ones in Table~\ref{tab:off_ep}, and the underestimate of $\gamma_0$ remains somewhat larger in the scalar field $S$ than in $G$.

\begin{table}[!htbp]%
\centering
\caption{Polar avoided crossings for a metric pulse at $x_{\rm obs}=30$ over $70\le t/M\le110$. Superscripts $G$ and $S$ denote the extracted field, and errors are defined in Eq.~\eqref{eq:avoid_bias}. The fixed-frequency residual ratios $\mathcal{R}_{\rm fix}^{(G,S)}$ use the mean of the metric-led pair together with the scalar-led and low-frequency poles. The last column implies  the metric rescaled envelope ratio $\mathcal A_G=|C_0+40C_1|/|C_0|$.}\label{tab:off_ep_polar}
\scriptsize
\renewcommand{\arraystretch}{1.16}
\setlength{\tabcolsep}{1.8pt}
\begin{tabular}{@{}ccccccccccc@{}}
\hline\hline
$\ell$ & $\frac{\Delta b}{b_{\rm EP}}$ & $b$ & $y_H^*$ & $M|\omega_1-\omega_2|$ & $M\omega_0$ & $M\omega_{1{\rm p}+{\rm sc}}^{(G)}$ ($\delta\gamma_0,\delta\gamma_{\mathcal S}$) & $\delta\gamma_0^{(S)}$ & $\mathcal{R}_{\rm fix}^{(G)}$ & $\mathcal{R}_{\rm fix}^{(S)}$ & $\mathcal A_G$ \\
\hline
$2$ & $-10\%$ & $169.404$ & $2.7776$ & $0.0396$ & $0.3581-0.1289\ii$ & $0.3603-0.1163\ii$ ($-9.7\%,-17.7\%$) & $-12.9\%$ & $12.2$ & $17.3$ & $2.25$ \\
$2$ & $-5\%$  & $178.815$ & $2.7825$ & $0.0274$ & $0.3613-0.1327\ii$ & $0.3618-0.1159\ii$ ($-12.6\%,-18.0\%$) & $-15.3\%$ & $24.7$ & $35.1$ & $2.30$ \\
$2$ & $+5\%$  & $197.638$ & $2.7923$ & $0.0264$ & $0.3775-0.1313\ii$ & $0.3645-0.1151\ii$ ($-12.4\%,-18.7\%$) & $-14.3\%$ & $38.6$ & $30.6$ & $2.40$ \\
$2$ & $+10\%$ & $207.049$ & $2.7962$ & $0.0367$ & $0.3793-0.1273\ii$ & $0.3656-0.1145\ii$ ($-10.0\%,-19.1\%$) & $-11.7\%$ & $20.4$ & $17.2$ & $2.48$ \\
\hline
$3$ & $-10\%$ & $61.173$ & $2.4856$ & $0.0614$ & $0.5394-0.1464\ii$ & $0.5486-0.1363\ii$ ($-6.9\%,-18.4\%$) & $-7.2\%$ & $8.8$ & $10.2$ & $2.47$ \\
$3$ & $-5\%$  & $64.571$ & $2.4901$ & $0.0427$ & $0.5447-0.1535\ii$ & $0.5522-0.1380\ii$ ($-10.1\%,-17.7\%$) & $-10.4\%$ & $16.2$ & $18.5$ & $2.49$ \\
$3$ & $+5\%$  & $71.368$ & $2.4983$ & $0.0413$ & $0.5715-0.1536\ii$ & $0.5593-0.1398\ii$ ($-9.0\%,-17.4\%$) & $-9.2\%$ & $17.9$ & $17.9$ & $2.65$ \\
$3$ & $+10\%$ & $74.767$ & $2.5018$ & $0.0574$ & $0.5754-0.1480\ii$ & $0.5627-0.1400\ii$ ($-5.4\%,-17.6\%$) & $-5.5\%$ & $10.6$ & $10.0$ & $2.78$ \\
\hline\hline
\end{tabular}
\end{table}%
\FloatBarrier

\section{Conclusion and discussion}\label{sec:conclusion}

We have investigated the gravitational QNMs and hyperbolicity of scalarized black holes on the $n=0$ branch. This branch was obtained from  the EsGB gravity with an exponential scalar coupling. Within the hyperbolic domain, we found four second-order exceptional points (EPs) where the fundamental mode and first overtone coalesce, one in each axial and metric-led (polar) sectors for $\ell=2$ and $3$ modes. We observed the appearance of four EPs from the study of their potentials surrounding the event horizon. 
In the axial sector, spontaneous scalarization deforms the Schwarzschild (Regge--Wheeler) potential outside the photon sphere, analogously to the localized deformations of the Schwarzschild potential by introducing the P\"oschl--Teller bump studied in Refs.~\cite{Cheung:2021bol,Cao:2025exceptionalline,OuldElHadj:2026vym,OuldElHadj:2026esa}.
For the polar sector, we derived two coupled master equations that reduce to  the Zerilli and massless scalar equations in the Schwarzschild limit.  At both polar EPs, decoupling the metric perturbation from  scalar perturbation leaves the fundamental mode and its first overtone separated, while restoring the coupling at fixed background brings them together with the same square-root scaling law found in the $(b,y_H)$ plane.
Encircling each EP along a closed loop exchanges the two modes, while near each EP the frequency separation follows a square-root scaling law and $1-|\langle u_1,u_2\rangle|$ decreases linearly with distance in parameter space.

Considering the $(\log_{10}b,y_H)$ plane in Figs. 3 and 12, we showed that the hyperbolic domain lies strictly within the domain of existence (horizon regularity: $\Delta_H>0$). The $\Delta_H\le0$-excluded region is small but it is extended up to $b_\Delta\simeq4.65$ inside the non-hyperbolic region, while the hyperbolicity boundary is connected from $\min_{r>r_H}c_{\rm pol,\Omega}^2=0$ to $\mathcal{F}_{\min}=0$ at $b_\times\simeq10.7$.
We noted that two radial speeds for the coupled polar sector are positive outside the horizon: $c_{g,r}(r)\ge 0$ and  $c_{s,r}(r)\ge 0$. 
All four $(0,1)$ EPs are located inside this hyperbolic domain in the unstable Schwarzschild region ($M/\lambda\le0.587$, $n=0$ branch) where these backgrounds are linearly stable against radial ($\ell=0$) perturbations.
In contrast, the two higher-overtone axial pairs lie slightly inside the $\mathcal{F}_{\min}=0$ hyperbolic boundary, while the inner polar pair lies in the small-$b$ non-hyperbolic region between $\Delta_H=0$ and $\min_{r>r_H}c_{\rm pol,\Omega}^2=0$.

When employing the time-domain analysis, we extracted the ringdown features of both axial and polar EPs.
After factoring out the exponential decay, the axial ringdown peak amplitudes grow approximately linearly with time at both axial EPs, as was expected for a double pole. Over $70\le t/M\le110$, a single damped sinusoid underestimates the damping rates by $18.7\%$ for $\ell=3$ and $17.6\%$ for $\ell=2$, whereas including the linear-in-time term recovers the frequency-domain values to within $0.5\%$. At the avoided crossings along nearby fixed-$b$ branches, single-pole fits still underestimate the damping rates of the least-damped modes by $8.0\%$--$12.0\%$.
In the coupled polar sector, modeling the metric-led contribution by a single damped sinusoid underestimates the EP damping rate by $17\%$--$21\%$,  even when the scalar-led fundamental mode is included. When including the linear-in-time term and the low-frequency mode recovers the complex EP frequency accurately across almost all channels (with an error near $1\%$ in the scalar-dominated quadrupole response). The slower decay of the scalar-led mode accounts for the late-time frequency shift in the off-diagonal responses and the damping-rate underestimate persists at nearby polar avoided crossings.

Consequently, on the hyperbolic $b=6$ solutions (Table I), all six hyperbolic coalescing backgrounds (Tables II, III), and time-evolution analysis (Table VII, VIII, IX, X),  all examined axial and polar gravitational modes with  the fundamental radial ($\ell=0$) mode  are damped. This implies that the $n=0$ branch is still stable, supporting that the $n=0$ branch of scalarzied black holes could be a candidate for astrophysical implications. 

Nonlinear EsGB simulations~\cite{Kovacs:2020pns,East:2021bqk} can clarify how a double pole manifests in coupled metric and scalar waveforms from collapse or merger initial data, while extending the spectral analysis to the scalar-led sectors ($\ell=0$, $\ell=1$, and higher $\ell\ge2$ overtones) will determine whether scalar-dominated modes exhibit analogous coalescences. For rotating and spin-induced scalarized Kerr black holes~\cite{Cunha:2019dwb,Xiong:2024urw,Lai:2026vxs}, the black-hole spin $a$ may supply a second parameter alongside the mass so that mode coalescence can occur at fixed scalar coupling $b$, and studies of polynomial and nonlinear GB couplings~\cite{Doneva:2021tvn,Zou:2024poly,Herdeiro:2026sur} can establish how the form of $f(\phi)$ shapes the EP spectrum.

\begin{acknowledgments}
This work is supported by the National Natural Science Foundation of China (NSFC, Grant No.\ 12365009), the Natural Science Basic Research Program of Shaanxi Province (Program No.\ 2026JC-YBMS-0083), and the Jiangxi Provincial Natural Science Foundation (Grant No.\ 20262BAC240347). Y.~S.~Myung was supported by the National Research Foundation of Korea (NRF) grant funded by the Korea government (MSIT) (Grant No.\ RS-2022-NR069013).
\end{acknowledgments}

\end{document}